\documentclass[prd,superscriptaddress,amsfonts,amssymb,amsmath,showpacs,twocolumn]{revtex4-2}
\usepackage{bm}
\usepackage{amsfonts}
\usepackage{latexsym}
\usepackage{graphicx}
\usepackage{amsmath}
\usepackage{palatino}
\usepackage{mathpazo}
\usepackage{textcomp}
\usepackage{float}
\usepackage{booktabs}
\usepackage{dcolumn}
\usepackage{booktabs}
\usepackage{multirow}
\usepackage{hyperref}
\hypersetup{colorlinks,citecolor=blue}
\usepackage{amsmath}
\usepackage{xcolor}
\usepackage{orcidlink}
\usepackage{epsfig}
\usepackage{caption}
\usepackage{subcaption}
\usepackage{commath}
\hypersetup{colorlinks,citecolor=blue}
\hypersetup{colorlinks=true,linkcolor=magenta,filecolor=magenta,    urlcolor=blue}

\def\be{\begin{equation}}
\def\ee{\end{equation}}
\def\bea{\begin{eqnarray}}
\def\eea{\end{eqnarray}}

\begin{document}

\title{Cosmological implications and Dynamical system analysis for phantom dark energy and Hessence dark energy on Amended FRW}
\author{Moumita Dinda,\orcidlink{0009-0004-4626-7840}}
\email{moumitadinda102@gmail.com}
\affiliation{Department of
Mathematics, Indian Institute of Engineering Science and
Technology, Shibpur, Howrah-711 103, India}
\author{Ratul Mandal\,\orcidlink{0009-0008-6515-5384}}
\email{ratulmandal2022@gmail.com}
\affiliation{Department of
Mathematics, Indian Institute of Engineering Science and
Technology, Shibpur, Howrah-711 103, India}

\author{Ujjal Debnath,\orcidlink{0000-0002-2124-8908}}
\email{ujjaldebnath@gmail.com} 
 \affiliation{Department of
 Mathematics, Indian Institute of Engineering Science and
 Technology, Shibpur, Howrah-711 103, India}

\begin{abstract}
   This work explores the cosmological evolution of two dark energy models, namely phantom dark energy and Hessence dark energy, in the context of an Amended Friedmann–Robertson–Walker (AFRW) universe. The impact of these scalar field models on the expansion history and the late-time development of the universe are investigated using the modified cosmological framework. The relevant Hubble parameter is obtained to characterize the cosmic expansion, and the field equations are developed for both hessence and phantom dark energy. The cosmological parameters are statistically constrained using Cosmic Chronometers (CC) and Baryon Acoustic Oscillation (BAO) datasets in order to evaluate the observational validity of the suggested theories. Following the presentation of the matching cosmological setup's field equation, we introduce suitable dimensionless variables and the cosmological field equations are converted into an autonomous dynamical systems. By identifying the critical points and using eigenvalue analysis to assess their stability, stable, unstable, and saddle solutions corresponding to various cosmic epochs can be found. The ensuing phase-space analysis shows how the cosmos behaves asymptotically and what circumstances lead to accelerated expansion. The study shows that the AFRW framework offers a consistent framework for studying scalar-field dark energy models, and that the combined dynamical systems analysis and observational constraints provide important insights into the long-term cosmological evolution and viability of phantom and hessence dark energy.
\end{abstract}
\maketitle
\vspace{0.5 cm}

\section{Introduction}\label{sec_1}
In the past century, Einstein introduced the  General Relativity theory, which was undoubtedly the most celebrated theory of modern physics. In General relativity, Einstein considered gravity as a geometrical property of space-time rather than an attracting force. But the unexpected discovery of the late-time acceleration phenomenon \cite{riess1998observational,perlmutter1999measurements,hinshaw2013nine,spergel2003first}, which shows that a transition from decelerating to accelerating expansion occurred at small redshifts $z$ of order $z\approx0.6$, forced researchers to reconstruct the foundations of General Relativity. In the last three decades, two major theoretical frameworks have been developed to explain the accelerated expansion phenomenon: the dark energy theory and the modified gravity theory. 
Dark energy, as its name refers to a mysterious fluid component that the Universe is filled with, and it generates adequate negative pressure which counters the gravitational effect and leads to an accelerated expansion. The  simplest dark energy framework can be constructed by adding a cosmological constant term $\Lambda$ in the right-hand side of the Einstein field equation, where $\Lambda$ acting as a source of dark energy. This framework is known as the $\Lambda$CDM model. The presence of dark matter \cite{salucci2020paradigms}, which is an important component of our universe, is postulated through the $\Lambda$CDM framework. Several observational datasets have proven the efficiency of the $\Lambda$CDM framework \cite{tanabashi2018review,alam2017clustering}. However, this model faces some serious theoretical drawbacks, most notably the cosmological constant problem \cite{padmanabhan2003cosmological,RevModPhys.61.1}, which indicates the difference between the measured vacuum energy density value and its theoretical prediction, and the cosmic coincidence problem \cite{PhysRevLett.82.896,PhysRevLett.85.4434}, which indicates the coincidence between dark matter and dark energy at the present epoch while evolving in a different manner. Moreover, the $\Lambda$CDM models face a serious problem at the observational stage, due to the "Hubble tension", which explores the significant difference between the present-day value of the Hubble function $H_0$ determined by the CMB measurement \cite{Planck:2018vyg} and the value obtained through the observation of the local universe at a low redshift \cite{huang2020hubble,pesce2020megamaser,di2021snowmass2021}. These theoretical drawbacks of the $\Lambda$CDM model motivate researchers to introduce different dynamical dark energy models. The simplest dynamical dark energy framework can be constructed by introducing a time-dependent scalar field $\phi$ with a self-interacting potential $V(\phi)$, with the gravitational action
\begin{eqnarray}\label{eq1}
    S=\int{\Bigg[\frac{\kappa^2}{2}R-\partial_\mu \phi\partial^\mu \phi-V(\phi)\Bigg]\sqrt{-g} d^4x}
\end{eqnarray}
The dark energy frameworks based on \eqref{eq1} are called the Quintessence models \cite{tsujikawa2013quintessence,chibakinetically,caldwell1998cosmological,wetterich1988cosmologies,ratra1988cosmological}. Some other dynamical dark energy models are K-essence \cite{armendariz2001essentials,armendariz2000dynamical}, tachyon \cite{bagla2003cosmology,sen2002tachyon}, camelion \cite{khoury2004chameleon,saaidi2012brane,saaidi2012quark}, quintom field \cite{elizalde2004late,nojiri2005properties} models. In recent years, these dark energy models have become remarkably successful in explaining the cosmological dynamics.  But there are still some intrinsic problems related to the observations. As presented in the literature \cite{banerjee2021hubble}, in the quintessence framework, the value of $H_0$ is always smaller in comparison to the $\Lambda$CDM model. Thus, the Hubble tension cannot be resolved in some quintessence model.\\\\
In this work, we have studied the cosmological dynamics of two different dark energy frameworks, namely, the phantom dark energy model and the H-essence dark energy model, in the amended FLRW background. An amended FLRW metric is an  extended form of the general FLRW metric and can be constructed through a conformally flat transformation \cite{ibison2007conformal} 
\begin{eqnarray}
    ds^2=a^2(\eta)\left(d\eta^2-dx^2\right)
\end{eqnarray}
This transformation relates the conformal time to the Universal time via $ dt = a (\eta) \, d\eta$. The phantom dark energy models were first introduced by Caldwell \cite{caldwell2002phantom} by pointing out that the observational data do not exclude the possibility of the dark energy equation of state parameter being constrained in the range $\omega<-1$. The phantom dark energy scenario is characterized by the negative kinetic term in the scalar field Lagrangian, resulting in an effective EoS parameter $\omega<-1$ and consequently an increase in the dark energy density as the universe evolves. As in this scenario, the Eos satisfying $\omega<-1$ violates the null energy condition with $p+\rho<0$, which is the sufficient condition for the conservation theorem. In \cite{cai2005cosmology}, the authors have studied the effect of the interaction of dark matter and dark energy on the cosmological evolution through the phantom framework. A scalar tensor formulation of phantom dark energy has been studied in \cite{gannouji2006scalar}. In the phantom dark energy model, the rapid growth of scale factor and energy density results in a super-accelerated regime in late time, and the Hubble parameter diverges at a finite time, this abrupt event is known as the Big-rip singularity. An extensive study on the singularity in phantom-like dark energy models is presented in \cite{nojiriproperties}. A study of cosmological dynamics in this framework through a detailed dynamical system analysis was presented in \cite{halderinteracting,roy2018dynamical}. \\\\
On the other hand, Hao Wei et al. in \cite{weihessence} introduce a new view of the quintom dark energy framework by considering a noncanonical complex scalar field dubbed as Hessence that plays the role of the quintom. In several existing quintom models, we need two independent real scalar fields to describe the dark energy effects. In the spintessence \cite{boylespintessence,gucan} dark energy models that have a single complex scalar field, they generally suffer from a serious theoretical drawback of Q-ball formation (A Q-ball is a nontopological soliton whose stability is guaranteed by some conserved charge  )\cite{kasuyadifficulty}. In the hessence dark energy framework, the problem of Q-ball formation is resolved. This model can reconstruct the phantom-like characteristics through the internal motion. Furthermore, a Chaplygin gas-like behavior at late time can be achieved in this framework by considering a proper potential. Further study on the cosmological evolution in the hessence dark energy model and avoiding the big rip singularity is presented in \cite{wei2005cosmological}. In \cite{alimohammadi2006attractor}, the authors investigate that for an arbitrary potential and hessence background matter interaction, some stable late time attractor solutions exist in this model. A dynamical system approach to study the dynamics of interacting hessence dark energy in $f(T)$ gravity was presented by Mondal et al in \cite{das2017dynamical}.\\\\
In the present work, we have studied two different dark energy models, namely the phantom dark energy models and the hessence model from two different perspectives. In the entire work we have considered the backround as a flat, homogenous amendend flrw framework. For both models, we have the energy exchange between dark matter and dark energy considered through two different interaction forms. First, we obtain the Hubble function for both models and study the evolution numerically. In this stage, the theoretical predictions of the models are compared with several observational datasets by using the MCMC (Monte Carlo Markov Chain) statistical method. This analysis allows us to obtain strong observational constraints on the model parameters. In the second stage, we study the dynamics of these cosmological frameworks using the dynamical system analysis method. In this analysis, we have reformulated the field equation into an autonomous dynamical system by using suitable dynamical variables. The critical points of the systems are obtained, and stability characteristics are investigated through the Lyapunov stability method. This analysis allows us to reconstruct the evolutionary phases of our universe, starting from a matter/radiation-dominated era to the late-time accelerated era, and obtain a deeper insight into the underlying cosmological dynamics.\\\\
The remainder of this paper is structured in the following way: In section\ref{sect2}, we have presented a basic introduction to the amended Flrw geomety, section \ref{sect3} includes fundamental equations and description of phantom and hessence dark energy model respectively. The study of these dark energy models with different observational datasets are presented in section \ref{sect4} and in section \ref{sect5} the complete dynamical system analysis of these dark energy models are presented briefly. Finally, the paper end with a valuable conclusion presented in section \ref{conclu} 

\section{Spatially flat cosmological framework based on the amended FRW metric}\label{sect2}
The metric describing a homogeneous and isotropic non-flat Amended Friedmann–Robertson–Walker (AFRW) universe is expressed as \cite{bhadra2024amended}:\begin{equation}
    ds^2 = -a^2(t)\,dt^2 + a^2(t)\left[\frac{dr^2}{1 - kr^2} + r^2 d\Omega_2^2\right]
\end{equation} where $a(t)$ measures the relative expansion or contraction of the universe. The parameter $k$ represents the curvature of space on cosmological scales in AFRW. The value of $k=0$
represents a spatially flat Euclidean geometry, $k=1$ describes a closed universe with positive curvature and the value $k=-1$ represents an open cosmological model with negative curvature. Assume that $p$ and $\rho$ represents the corresponding pressure and energy density of the perfect fluid. The associated energy-momentum tensor takes the following form \begin{equation}
T_{\mu\nu} = (\rho + p)\,u_{\mu}u_{\nu} + p\,g_{\mu\nu}
\end{equation} where $T_{\mu \nu}$ describe the energy momentum in spacetime, $p$ is the isotropic pressure, $\rho$ is the energy density, $u_\mu$ is the four velocity of the fluid with $u_\mu u^\mu=-1$ and $g_{\mu\nu}$ is the metric tensor. \\ 
Here consider a spatially flat FRW model with the cosmological constant set to $\Lambda=0$. For the AFRW universe, the radius of the apparent horizon, denoted by \(\tilde{r}_h\), is expressed as 
\begin{equation}
\tilde{r}_h = \frac{a}{H},
\end{equation}
Where the Hubble parameter is expressed as
\begin{equation}
H = \frac{\dot{a}}{a}.
\end{equation}

The modified Friedmann equation for the AFRW universe in Einstein's gravity, filled with a fluid having energy density $\rho$ and pressure $p$, is given by \cite{bhadra2024amended}
\begin{equation}\label{e4}
\frac{H^2}{a^2} = \frac{8\pi G}{3}\rho.
\end{equation}
and \begin{equation}\label{e5}
    \dot{H} = -\frac{4\pi G a^2}{3}(\rho + 3p)
\end{equation}In this expression, \(G\) represents Newton's gravitational constant, with \(8\pi G\) normalized to unity. \\ The energy conservative equation is \begin{equation}\label{e6}
    \dot{\rho} + 3H(\rho + p) = 0
\end{equation} We consider the universe to consist of dark matter and dark energy components. Using Eq. \(\ref{e6}\), the energy density of dust matter can be independently obtained as follows:
\begin{equation}
    \rho_m = \rho_{m0}\, a^{-3}
\end{equation} where $\rho_{m0}$ is the constant for integration.

\section{DARK ENERGY MODELS}\label{sect3}
We explore two alternative dark energy frameworks in this section, namely phantom dark energy, Hessence model, within the cosmological framework of the Amended Friedmann–Robertson–Walker (AFRW) model. We present the basic formulation of these models and investigate their cosmological implications, particularly their role in explaining the accelerated cosmic expansion.
\subsection{Phantom dark energy} 
The observed acceleration of the Universe at late times has stimulated investigations into dark energy, a mysterious cosmic component associated with negative pressure. The energy density (\(\rho_{DE}\)) and pressure (\(p_{DE}\)) of dark energy are related through the equation-of-state (EoS) parameter \begin{equation}
    \omega=\frac{p_{DE}}{\rho_{DE}}
\end{equation} characterize its evolution.
A phantom field can be represented by a scalar field ($\phi$) with a negative kinetic contribution. The corresponding energy density and pressure of the phantom field are given by \cite{halder2025interacting}

\begin{equation}\label{e10}
  \rho_{\phi}=-\frac{1}{2}\dot{\phi}^{2}+V(\phi)
\end{equation}
and
\begin{equation}\label{e11}
   p_{\phi}=-\frac{1}{2}\dot{\phi}^{2}-V(\phi) 
\end{equation}
The term \(V(\phi)\) denotes the potential associated with the scalar field. The scalar field potential is assumed to follow an exponential parametrization, which can be expressed as
\begin{equation}
    V(\phi)=e^{\lambda\phi},
\end{equation}
where \(\lambda\) represents the slope parameter characterizing the potential.\\ 
So, the energy conservative equation (\ref{e6}) can be written as \begin{equation}\label{e13}
    \dot{\rho_{\phi}} + 3H(\rho_{\phi} + p_{\phi}) = -Q
\end{equation} Where $Q$ is the interaction term. We discuss two cases of phantom dark energy on AFRW that is without interaction $Q=0$ and with interaction term $Q=3\rho_{\phi} H$ scenarios. \\ For $Q=0$, using equation (\ref{e10}) in equation (\ref{e13}), we have the modified Klein-Gordan equation : \begin{equation}
    \ddot{\phi} + 3H\dot{\phi}-V_{,\phi}=0
\end{equation}
The dimensionless density parameters regarding the scalar field and the matter sector are given as follows: \begin{align}
    \Omega_{\phi} = \frac{a^2 \rho_{\phi}}{3H^2}, \Omega_{m} = \frac{a^2 \rho_{m}}{3H^2}
\end{align} where \begin{equation}
    \Omega_{\phi}+\Omega_m=1
\end{equation}\\ Substituting equation (\ref{e10}) and (\ref{e11}) into equation (\ref{e4}), (\ref{e5}) and considering $ 8\pi G=1 $, we obtain the following expression: \begin{align}\label{e15}
    &\frac{3H^2}{a^2} = \rho_m +V(\phi)-\frac{\dot{\phi^2}}{2} \nonumber \\ &
    \dot{H}=-\frac{a^2}{6} (\rho_m -2\dot{\phi^2}-2V(\phi)) 
\end{align} The effective equation-of-state parameter \(\omega_{\mathrm{eff}}\) and the deceleration parameter \(q\) are expressed as follows \begin{equation}\label{e18}
\omega_{\mathrm{eff}} = \frac{p_{\mathrm{total}}}{\rho_{\mathrm{total}}}=-\frac{1}{3}-\frac{2}{3}\frac{\dot{H}}{H^2}
\end{equation}\begin{equation}\label{e19}
q = \frac{1}{2}\left(1 + 3\omega_{\mathrm{eff}}\right)=-\frac{\dot{H}}{H^2}
\end{equation} where in Amended FRW universe, $\omega_{eff}$ describes the overall behavior of the universe.$\omega_{eff}=\frac{1}{3}$ represents the radiation dominated universe, $\omega_{eff}=0$ indicates matter dominated universe and $\omega_{eff}=-1$ describes the de-sitter universe.  $\omega_{eff}<\frac{1}{3}$ refers accelerating universe. And the deceleration parameter $q$ tells us whether universe is accelerating or decelerating. $q>1$ represents universe expansion is decelerating, $q=1$ refers universe rate constant and $q<1$ represents universe expansion is accelerating. 
\subsection{Hessence dark energy}
Following \cite{alimohammadi2006attractor}, a non-canonical complex scalar field introduces the hessence field \begin{equation}
    \Phi=\phi_1+i\phi_2
\end{equation} with lagrangian density
\begin{eqnarray}
    \mathcal{L}_h&=&\frac{1}{4}[(\partial_\mu \Phi)^2+(\partial_\mu \Phi^*)^2]-U(\Phi^2+\dot{\Phi^2)}\nonumber\\
    &=&\frac{1}{2}[(\partial_\mu \phi)^2-\phi^2 (\partial_\mu \theta)^2]-V(\phi)
\end{eqnarray}
where \begin{eqnarray}
    \phi_1=\phi cosh\theta ,  \phi_2=\phi sinh\theta
\end{eqnarray} are used to define the new fields. When regarded as homogeneous, The evolution equations for the scalar fields \(\phi\) and \(\theta\) in a spatially flat FRW background with scale factor \(a(t)\) are given by \begin{eqnarray}
\ddot{\phi}
+3H\dot{\phi}
+\phi\dot{\theta}^{\,2}
+V_{,\phi}
=0.\\
\phi^{2}\ddot{\theta}
+\left(2\phi\dot{\phi}
+3H\phi^{2}\right)\dot{\theta}
=0.\label{e50}
\end{eqnarray} 
where $H=\dot{a}/a$ denotes the Hubble parameter. The overdot denotes differentiation with respect to cosmic time \(t\), whereas the subscript \({,\phi}\) indicates a derivative with respect to the scalar field \(\phi\). Equation (\ref{e50}) implies \begin{equation}
Q = a^{3}\phi^{2}\dot{\theta} = \mathrm{constant.}
\end{equation} The quantity ($Q=a^{3}\phi^{2}\dot{\theta}$) is a conserved charge associated with the internal symmetry of the hessence field and therefore remains constant during the cosmological evolution.\\ The energy density and pressure associated with the Hessence dark energy component can be expressed as follows
\begin{eqnarray}
p_h
&=&
\frac{1}{2}\dot{\phi}^{\,2}
-
\frac{Q^{2}}{2a^{6}\phi^{2}}
-
V(\phi).\\
\rho_h
&=&
\frac{1}{2}\dot{\phi}^{\,2}
-
\frac{Q^{2}}{2a^{6}\phi^{2}}
+
V(\phi).
\end{eqnarray}
The EoS of hessence model is $\omega_{eff}=\frac{p_h}{\rho_h}$, from the expressions, it follows that the equation-of-state
parameter satisfies
\[
\omega_{eff} \geq -1
\]
when
\[
\dot{\phi}^{\,2}\geq \frac{Q^{2}}{a^{6}\phi^{2}},
\]
whereas
\[
\omega_{eff}<-1
\]
for
\[
\dot{\phi}^{\,2}<\frac{Q^{2}}{a^{6}\phi^{2}}.
\]
The transition across the phantom divide, $\omega_{eff}=-1$, takes place when
\[
\dot{\phi}^{\,2}=\frac{Q^{2}}{a^{6}\phi^{2}}.
\]

\section{Methodology and data description} \label{sect4}
The Hubble and Pantheon+ observational data are essential for studying the characteristics of dark energy (DE) and the history of the universe's expansion in cosmology. The cosmological parameters are constrained using observational datasets, including Pantheon+, BAO and \(H(z)\) measurements. Accurately determining the expansion rate is made possible by the $H(z)$ data, Which helps elucidate the energy constituents of the Universe and the physical processes responsible for its ongoing acceleration. Without making any assumptions about the universe's beginning, essential cosmic chronometer (CC) observations determine the rate of cosmic expansion directly and independently of cosmological hypotheses. As a result, these data sets serve as separate instruments for limiting cosmological model parameters.\\ 
\subsection{Cosmic Chronometers (CC) Data} The cosmic chronometer technique estimates the Hubble expansion rate, \(H(z)\), in a model-independent way through measurements of the age differences between passively evolving galaxies. This method treats huge, early-type galaxies that have very little star production as cosmic clocks. The expansion rate is obtained from the relation \cite{jimenez2002constraining,moresco2015raising,stern2010cosmic} \begin{equation}
    H(z)=-\frac{1}{1+z} \frac{dz}{dt}
\end{equation}
The associated chi-square statistic can be expressed as follows
\begin{equation}
\chi^2_{\mathrm{CC}} = \sum_{i} \frac{\left[H_{\mathrm{obs}}(z_i) - H_{\mathrm{th}}(z_i)\right]^2}{\sigma_i^2},
\end{equation}
where $H_{\mathrm{th}}(z)$ is the theoretical prediction from the cosmological model under consideration.

\subsection{Baryon Acoustic Oscillations (BAO)}

Baryon acoustic oscillations originate from sound waves within the photon-baryon plasma of the primordial Universe, resulting in a distinctive mark on the large-scale structure. The corresponding sound horizon scale $r_s$ acts as a standard ruler for cosmological distance measurements.

BAO observations \cite{adame2025desi,alam2021completed} constrain combinations of the angular diameter distance $D_A(z)$ and the Hubble parameter $H(z)$, commonly expressed as
\begin{align}
\frac{D_M(z)}{r_s}, \quad H(z)\,r_s, \quad \text{or} \quad
D_V(z) = \left[(1+z)^2 D_A^2(z)\frac{cz}{H(z)}\right]^{1/3}.
\end{align}

The BAO dataset is obtained from large-scale galaxy surveys such as SDSS and 6dF, and includes measurements at discrete redshifts with associated covariance matrices.

The BAO chi-square function is written as
\begin{equation}
\chi^2_{\mathrm{BAO}} = \Delta \mathbf{D}^{T}\mathbf{C}^{-1}\Delta \mathbf{D},
\end{equation}
where $\Delta \mathbf{D}$ quantifies the discrepancy between the measured and predicted BAO distance observables and $\mathbf{C}$ describes the corresponding covariance structure.

\subsection{Joint Analysis}

Assuming statistical independence between the datasets, the total likelihood function is given by
\begin{equation}
\mathcal{L}_{\mathrm{tot}} \propto \exp\left[-\frac{1}{2}\left(\chi^2_{\mathrm{CC}} + \chi^2_{\mathrm{BAO}}\right)\right].
\end{equation}

This combined analysis allows for tighter constraints on cosmological parameters, including the Hubble constant, dark energy parameters, and model-specific quantities.
\subsection{Observational and Statistical results}
\begin{figure*}[t]
    \centering
    \includegraphics[width=0.75\textwidth]{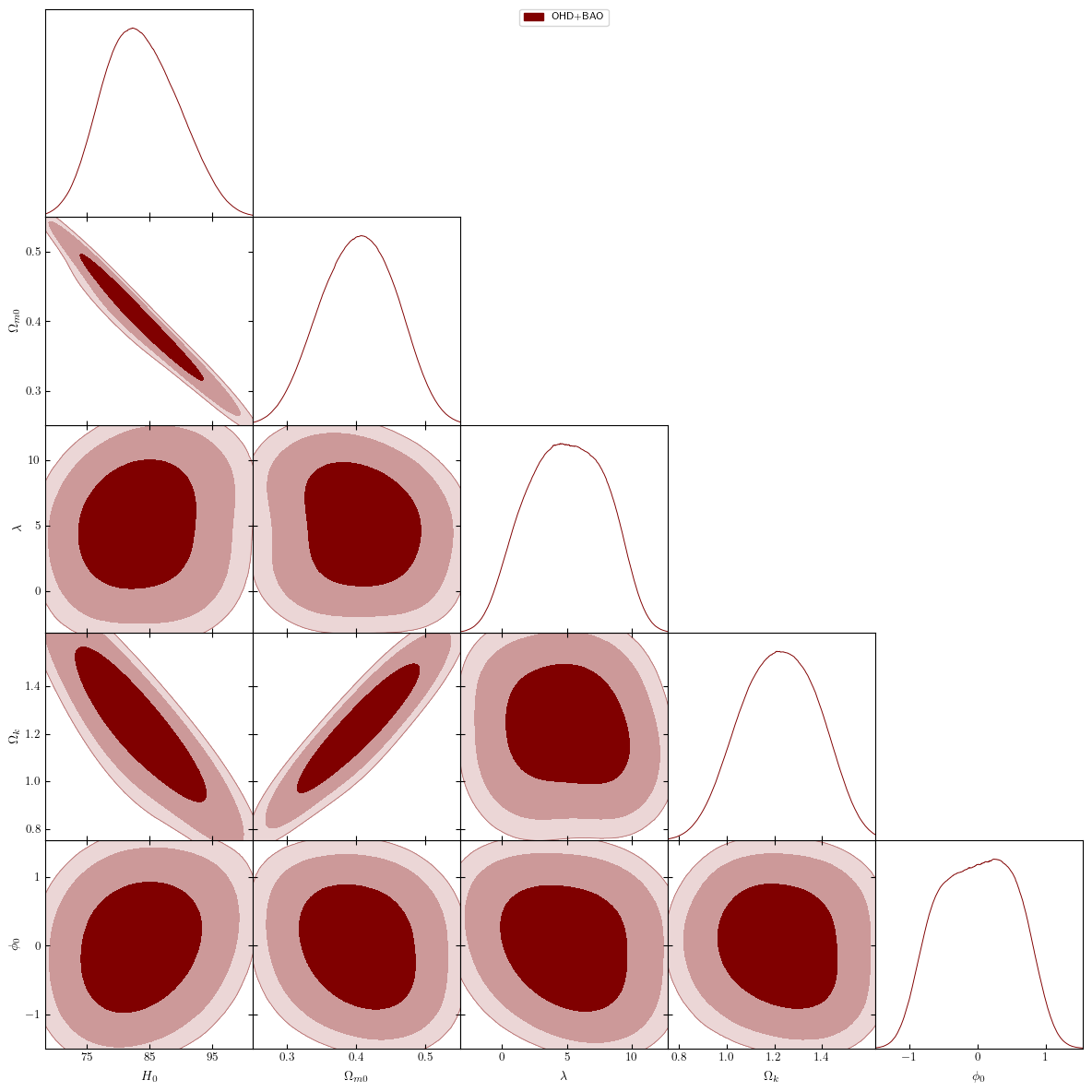}
    \caption{Contour plot for the Phantom dark energy model. The marginalized posterior distributions for each parameter are displayed in the diagonal panels: $H_0$ $(kms^{-1} Mpc^{-1})$, $\Omega_{m0}$, $\lambda$, $\Omega_k$ and $\phi_0$. The $1\sigma$ and $2\sigma$ confidence contours for the parameter pairs are shown in the off-diagonal panels. All the constrains are derived from OHD+BAO data.}
    \label{fig17}
\end{figure*}

\begin{figure*}[t]
    \centering
    \includegraphics[width=0.75\textwidth]{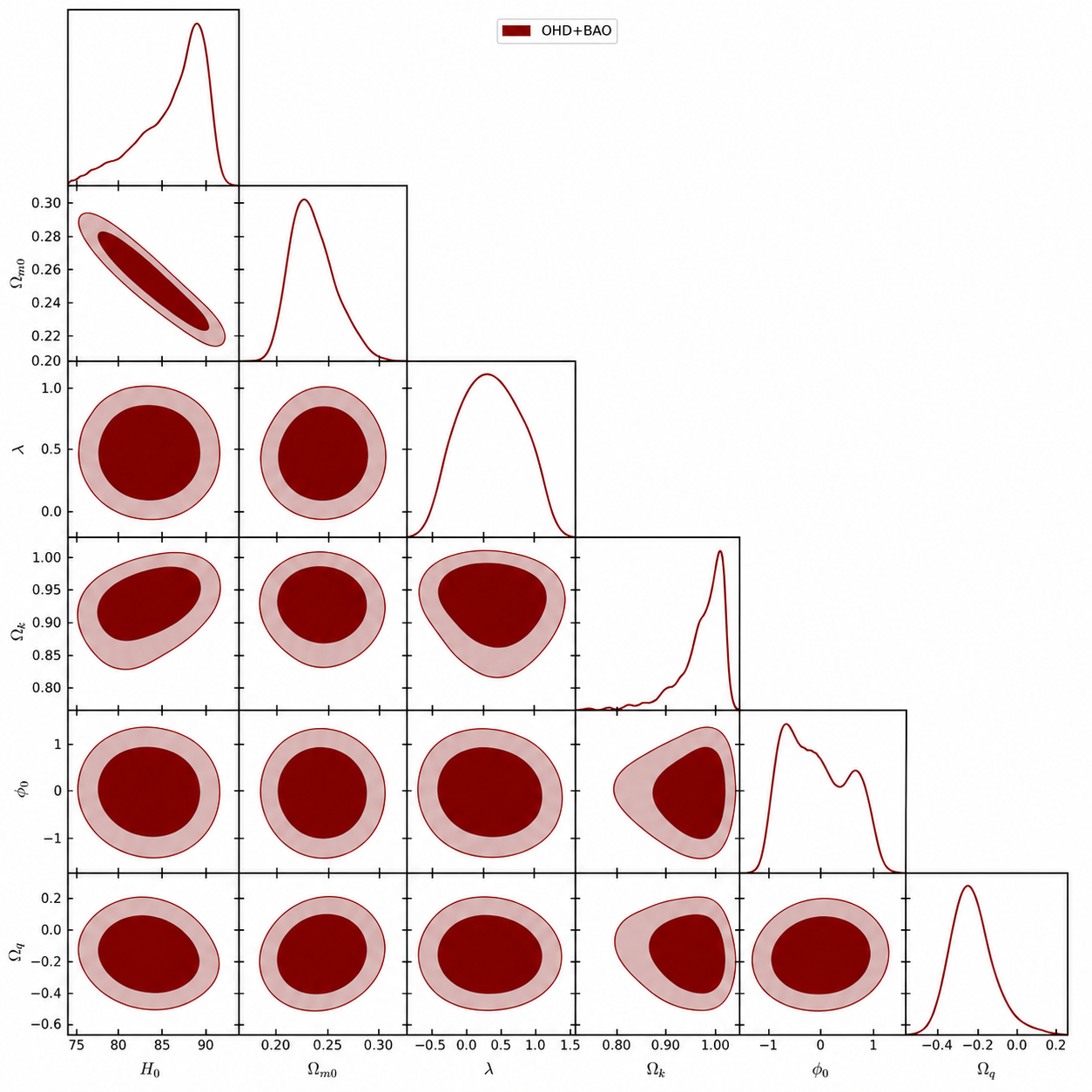}
    \caption{Contour plot for the Hessence model. The marginalized posterior distributions for each parameter are displayed in the diagonal panels: $H_0$ $(kms^{-1} Mpc^{-1})$, $\Omega_{m0}$, $\lambda$, $\Omega_k$, $\phi_0$ and $\Omega_q$. The $1\sigma$ and $2\sigma$ confidence contours for the parameter pairs are shown in the off-diagonal panels. All the constrains are derived from OHD+BAO data.}
    \label{fig18}
\end{figure*}

Fig[\ref{fig17}] and Fig[\ref{fig18}] represents the triangle plots, which represents the posterior distribution of phantom dark energy model and Hessence dark energy model on AFRW respectively. The best-fitted values of each parameters are given in Table I.

\begin{table}[t]
\centering
\label{tab33}
\resizebox{\columnwidth}{!}{%
\begin{tabular}{|c|c|c|c|}
\hline
\textbf{Model} & \textbf{Parameter} & \textbf{Prior} & \textbf{Best-fit Value} \\
\hline

\multirow{5}{*}{Phantom Dark Energy}
& $H_0$ & $[50,100]$ & $75.7959 \pm 4.8$ \\
& $\Omega_{m0}$ & $[0,1]$ & $0.453 \pm 0.022$ \\
& $\lambda$ & $[0,10]$ & $5.53515489 \pm 0.0$ \\
& $\Omega_k$ & $[0,2]$ & $1.00 \pm 0.34$ \\
& $\phi_0$ & $[-1,1]$ & $-0.11665 \pm 0.0$ \\
\hline

\multirow{6}{*}{Hessence}
& $H_0$ & $[50,100]$ & $80.1965 \pm 5.8$ \\
& $\Omega_{m0}$ & $[0,1]$ & $0.2412 \pm 0.4$ \\
& $\lambda$ & $[0,10]$ & $5.05720806 \pm 0.1$ \\
& $\Omega_k$ & $[0,2]$ & $0.982892652 \pm 0.1$ \\
& $\phi_0$ & $[-1,1]$ & $-0.0504 \pm 0.21$ \\
& $\Omega_q$ & $[-1,1]$ & $-0.03117 \pm 0.21$ \\
\hline

\end{tabular}
}
\caption{Best-fit parameters for the Phantom Dark Energy and Hessence Dark Energy models.}
\end{table}

\subsection{Hubble parameter}\label{subsecE}
Within this subsection, we will discuss the expression of the Hubble parameter for both the phantom dark energy and the Hessence dark energy models. The Hubble functions are obtained by numerically solving second-order nonlinear differential equations.  For phantom dark energy model, we get the expression of Hubble function is \begin{equation}
    H(z)=H_0 \sqrt{\Omega_{m0}(1+z)+\frac{1}{(1+z)^2}[\frac{e^{\lambda \phi_0}}{3H_0^2}-\Omega_k]}
\end{equation} where we choose $\Omega_{m0}=\frac{\rho_{m0}}{3H^2_0}$, $\Omega_k=\frac{\dot{\phi^2}}{3H^2_0}$, $V(\phi)=e^{\lambda \phi_0}$. \\ And for the Hessence model, we have the expression of Hubble function as: 
\begin{equation}
\begin{aligned}
H(z) = H_0 \Bigg[&
\Omega_{m0}(1+z)
+\frac{\Omega_k}{(1+z)^2} \\
&-\Omega_Q(1+z)^4
+\frac{e^{\lambda\phi_0}}
{3H_0^2(1+z)^2}
\Bigg]^{1/2}.
\end{aligned}
\end{equation}
Here $\Omega_{m0}=\frac{\rho_{m0}}{3H_0^2}$, $\Omega_k=\frac{\dot{\phi^2}}{6H_0^2}$, $\Omega_Q=\frac{Q^2}{6H_0^2 \phi^2}$, $V(\phi)=e^{\lambda \phi_0}$.

\section{ ANALYSIS OF STABILITY} \label{sect5}
In this part of the analysis, we analyze the cosmological models governed by the evolution equations (\ref{e4}) and (\ref{e5}) for both phantom and Hessence dark energy scenarios. In particular, we investigate the linear stability properties of the system's critical points are examined to understand the underlying cosmological dynamics and the possible evolutionary scenarios predicted by these models.
\subsection{An Overview of Stability Analysis for Dynamical Systems}
Dynamical systems provide a mathematical framework for investigating the evolution of a system's state variables with respect to time or another independent variable. In general, an (n)-dimensional continuous dynamical system can be expressed as a set of first-order ordinary differential equations,
$[
\frac{d\mathbf{x}}{dt}=\mathbf{F}(\mathbf{x}),
]$
where
$\mathbf{x}=(x_1,x_2,\ldots,x_n)^T$
is the state vector and
$\mathbf{F}(\mathbf{x})=
\left(F_1(\mathbf{x}),F_2(\mathbf{x}),\ldots,F_n(\mathbf{x})\right)^T$
represents the vector field governing the evolution of the system. Thus, the system may be written explicitly as
\begin{eqnarray*}
 \frac{dx_i}{dt}=F_i(x_1,x_2,\ldots,x_n) , \qquad i=1,2,\ldots,n.  
\end{eqnarray*}
 
The fundamental objective of stability analysis is to investigate how the solutions of a dynamical system respond to small perturbations of their initial conditions. In particular, stability analysis determines whether a system remains close to an equilibrium state after a small disturbance or whether the disturbance grows with time and causes the system to deviate from the considered state.
\\
An equilibrium point, also known as a fixed point or critical point, is a point ($\mathbf{x}^{*}$) in the phase space at which the system remains unchanged with time. It is therefore defined by
$\mathbf{F}(\mathbf{x}^{*})=\mathbf{0}$,
or, equivalently,
$F_i(\mathbf{x}^{*})=0,
\qquad i=1,2,\ldots,n.$
The behavior of trajectories in the neighborhood of an equilibrium point determines its stability. To examine this behavior, consider a small perturbation around the equilibrium point,
$\mathbf{x}(t)=\mathbf{x}^{*}+\boldsymbol{\xi}(t),$
where ($\boldsymbol{\xi}(t)$) represents a small displacement from ($\mathbf{x}^{*}$). Substituting this expression into the dynamical system gives
$\frac{d}{dt}\left(\mathbf{x}^{*}+\boldsymbol{\xi}\right)
\mathbf{F}\left(\mathbf{x}^{*}+\boldsymbol{\xi}\right)$.
Since ($\mathbf{x}^{*}$) is an equilibrium point,
$\mathbf{F}(\mathbf{x}^{*})=\mathbf{0}$.
Expanding the vector field in a Taylor series around ($\mathbf{x}^{*}$), we obtain
$\mathbf{F}(\mathbf{x}^{*}+\boldsymbol{\xi})$
$\mathbf{F}(\mathbf{x}^{*})
+
J(\mathbf{x}^{*})\boldsymbol{\xi}
+
\mathcal{O}(|\boldsymbol{\xi}|^2)$,
where (J($\mathbf{x}^{*}$)) is the Jacobian matrix evaluated at the equilibrium point. Neglecting the higher-order terms, the linearized system becomes
$\frac{d\boldsymbol{\xi}}{dt}$
$J(\mathbf{x}^{*})\boldsymbol{\xi}$,
where
$J(\mathbf{x}^{*})
\left[
\frac{\partial F_i}{\partial x_j}
\right]_{\mathbf{x}=\mathbf{x}^{*}}$
is the  $(n\times n)$ Jacobian matrix. In matrix form,

\begin{center}
$J(\mathbf{x}^{*})=
\left.
\begin{pmatrix}
\dfrac{\partial F_1}{\partial x_1} &
\dfrac{\partial F_1}{\partial x_2} &
\cdots &
\dfrac{\partial F_1}{\partial x_n}
\\
\dfrac{\partial F_2}{\partial x_1} &
\dfrac{\partial F_2}{\partial x_2} &
\cdots &
\dfrac{\partial F_2}{\partial x_n}
\\
\vdots & \vdots & \ddots & \vdots
\\
\dfrac{\partial F_n}{\partial x_1} &
\dfrac{\partial F_n}{\partial x_2} &
\cdots &
\dfrac{\partial F_n}{\partial x_n}
\end{pmatrix}
\right|_{\mathbf{x}=\mathbf{x}^{*}}.$
\end{center}
The eigenvalues of the Jacobian matrix are used to investigate the stability of the equilibrium point in its local neighborhood. These eigenvalues are obtained from the characteristic equation
$\det\left[J(\mathbf{x}^{*})-\lambda I\right]=0$,
where (I) is the identity matrix and
$\lambda_1,\lambda_2,\ldots,\lambda_n$
represent the eigenvalues of the corresponding Jacobian matrix. The sign of the real part of each eigenvalue determines the behavior of small perturbations in the corresponding direction of the phase space.
\begin{itemize}
    \item If all eigenvalues satisfy
$
\operatorname{Re}(\lambda_i)<0,
\qquad i=1,2,\ldots,n,
$then all sufficiently small perturbations decay with time. Consequently,
$\boldsymbol{\xi}(t)\longrightarrow \mathbf{0}
\qquad \text{as} \qquad t\longrightarrow\infty,$
and the equilibrium point is locally asymptotically stable. Such a point is commonly referred to as a stable node or sink when the eigenvalues are real, and as a stable spiral or focus when complex eigenvalues are present.
\end{itemize}
\begin{itemize}
    \item 
If at least one eigenvalue satisfies
$\operatorname{Re}(\lambda_i)>0,$
then the corresponding perturbation grows with time. In this case, the trajectories diverge from the equilibrium point, and the equilibrium is unstable. If all eigenvalues have positive real parts,
$\operatorname{Re}(\lambda_i)>0,
\qquad \forall i,$
the equilibrium point is a source or a repeller.
\end{itemize}
\begin{itemize}
    \item If the eigenvalues contain both positive and negative real parts, that is,
$
\operatorname{Re}(\lambda_i)>0
$for at least one eigenvalue and
$\operatorname{Re}(\lambda_j)<0$
for at least one other eigenvalue, the critical point is classified as a saddle point. In this case, perturbations diminish in certain directions while increasing in others. Consequently, the equilibrium point is unstable. 
\end{itemize}
The presence of complex eigenvalues leads to oscillatory behavior. For a pair of complex conjugate eigenvalues,
$\lambda_{1,2}=\alpha\pm i\beta,$
the real part ($\alpha$) determines whether the perturbations grow or decay, whereas the imaginary part ($\beta$) determines the oscillation frequency. Thus,
$\alpha<0$
corresponds to a stable spiral or focus,
$\alpha>0$
corresponds to an unstable spiral or focus, and
$\alpha=0$
indicates that the linearized system alone is insufficient to determine the stability.\\
A critical point is classified as hyperbolic when none of the eigenvalues of the Jacobian matrix has zero real part,
$\operatorname{Re}(\lambda_i)\neq 0,
\qquad i=1,2,\ldots,n.$
For a hyperbolic equilibrium point, the linearized system provides the local qualitative behavior of the nonlinear system. Hence, the stability nature of the critical point can be determined by analyzing the eigenvalues of the corresponding Jacobian matrix.\\
However, if at least one eigenvalue satisfies
$\operatorname{Re}(\lambda_i)=0,$
the equilibrium point is non-hyperbolic. In this situation, the linearized system cannot provide a definitive conclusion about stability because the corresponding perturbation neither grows nor decays at the linear order. The higher-order nonlinear terms may then determine the actual behavior of the system. Therefore, additional methods, such as Lyapunov's direct method, center manifold theory, normal form analysis, or higher-order nonlinear analysis, may be required.\\
The stability of an equilibrium point may also be described using the concept of Lyapunov stability. An equilibrium state \(\mathbf{x}^{*}\) is considered stable in the Lyapunov sense if, for every \(\varepsilon>0\), there exists a positive constant \(\delta>0\) such that the condition
\[
\left|\mathbf{x}(0)-\mathbf{x}^{*}\right|<\delta
\]

ensures that
\[
\left|\mathbf{x}(t)-\mathbf{x}^{*}\right|<\varepsilon,
\qquad \forall t\geq 0.
\]
This means that trajectories that start sufficiently close to the equilibrium point remain close to it for all future times. If, in addition,
$\lim_{t\rightarrow\infty}
|\mathbf{x}(t)-\mathbf{x}^{*}|=0,$
then the equilibrium point is asymptotically stable. If the convergence occurs exponentially, such that
$|\mathbf{x}(t)-\mathbf{x}^{*}|
\leq
C e^{-\alpha t}
|\mathbf{x}(0)-\mathbf{x}^{*}|,
\qquad C>0,\quad \alpha>0,$
the equilibrium point is said to be exponentially stable.\\
The overall classification of equilibrium points based on the eigenvalues of the Jacobian matrix can be summarized as
\begin{table}[htbp]
\centering
\label{tab:stability}
\scriptsize
\begin{tabular}{c|c}
\hline
\textbf{Eigenvalue condition} & \textbf{Stability classification} \\
\hline
$\operatorname{Re}(\lambda_i)<0,\ \forall i$
& Asymptotically stable \\[4pt]

$\operatorname{Re}(\lambda_i)>0,\ \forall i$
& Unstable source \\[4pt]

$\operatorname{Re}(\lambda_i)<0$ for some $i$ and
$\operatorname{Re}(\lambda_j)>0$ for some $j$
& Saddle point \\[4pt]

$\operatorname{Re}(\lambda_i)=0$ for at least one $i$
& Non-hyperbolic; inconclusive \\
\hline
\end{tabular}
\caption{Stability classification based on the eigenvalues of the Jacobian matrix.}
\end{table}

Therefore, stability analysis provides a systematic method for understanding the local behavior of dynamical systems near their equilibrium points. By identifying the equilibrium states, constructing the Jacobian matrix, and analyzing its eigenvalues, one can determine whether nearby trajectories converge toward, diverge from, or partially approach the equilibrium state. While linearization and eigenvalue analysis are sufficient for hyperbolic equilibrium points, non-hyperbolic points require more advanced nonlinear techniques. Consequently, stability analysis forms a fundamental component of the qualitative study of dynamical systems and provides important insight into their long-term behavior without requiring explicit solutions of the governing differential equations.

\subsection{Formulation of dynamical systems for phantom dark energy on AFRW}
In this subsection, we analyze the dynamical system of the phantom dark energy model for both non-interacting and interacting scenarios. For the interacting case, We adopt the following form of the interaction term $Q=\beta a^2(t)\rho_m\dot{\phi}$ here, \(\beta\) is the coupling constant, \(a(t)\) is the scale factor, \(\rho_m\) represents the dark matter energy density, and \(\dot{\phi}\) denotes the time derivative of the scalar field \(\phi\).

\subsubsection{Non-interaction $Q=0$}
To build the autonomous dynamical system for phantom dark energy on AFRW, the following dimensionless variables are introduced: \begin{align} \label{e17}
    x_1=\frac{a^2 \rho_m}{3H^2}, x_2=\frac{a^2 V(\phi)}{3H^2}, x_3=\frac{\dot{\phi}}{H}, x_4=a^2
\end{align} Using the above transformations (\ref{e17}) the equation (\ref{e15}) becomes : \begin{equation}
    1=x_1+x_2-\frac{1}{6} x_3^2 x_4
\end{equation} Also using the transformations (\ref{e17}) in the equation (\ref{e15}), we have the expression of Hubble parameter and it's derivative as : \begin{equation}
    \frac{\dot{H}}{H^2}=-\frac{1}{2}+ \frac{3}{2} x_2 +\frac{1}{4} x_3^2x_4 
\end{equation} Using the transformation (\ref{e17}) in (\ref{e18}) and (\ref{e19}), the expression of $\omega_{eff}$ and $q$ becomes \begin{align}\label{}
    \omega_{eff}= -x_2-\frac{1}{6} x_3^2 x_4\\ \label{}
    q=\frac{1}{2}-\frac{3}{2} x_2 - \frac{1}{4} x_3^2 x_4
\end{align}
The modified Klein-Gordan equation is : \begin{equation}
    \ddot{\phi}+3H\dot{\phi}-V_{,\phi}=0
\end{equation}
\\The corresponding expression for the dark-sector density parameter, following the transformation, is given by: \begin{align}\label{}
    & \Omega_m=\frac{a^2\rho_m}{3H^2}=x_1\\ \label{}
    & \Omega_{\phi}=\frac{a^2 \rho_{\phi}}{3H^2}=x_2-\frac{1}{6} x_3^2 x_4
\end{align}  
Now differentiating the variables defined in equation (\ref{e17}) with respect to $N=log_ea(t)$ and using the conservative equation, we have the following autonomous dynamical systems : \begin{align}
    &\label{e27} \frac{dx_2}{dN}=\frac{1}{3}[3\lambda x_2 x_3 + 6x_2(\frac{3}{2}-\frac{3}{2} x_2 -\frac{1}{4} x_3^2 x_4)]\\
    &\label{e28} \frac{dx_3}{dN}=\frac{3\lambda x_2}{x_4}-3x_3-x_3(-\frac{1}{2}+\frac{3}{2} x_2+\frac{1}{4} x_3^2 x_4)\\
    &\label{e29} \frac{dx_4}{dN}=2x_4
\end{align}For the autonomous systems ~\eqref{e27}--\eqref{e29} the critical points are given in Table \ref{tab:tabl2}. Next we have to calculate the Jacobian matrix corresponding to that dynamical systems and then find out the eigen values at critical points. This eigen values are given in Table \ref{tab:table3}.
\begin{table}[!htbp]
\centering

\large   

\renewcommand{\arraystretch}{1.8}  
\setlength{\tabcolsep}{10pt}       

\begin{tabular}{|c|c|c|c|}
\hline
Critical point  & $x_2$ & $x_3$ & $x_4$  \\
\hline

$A_1$ & 0 & $x_3$ & 0  \\

$A_2$ & 0 & $-\frac{3}{\lambda}$ & 0 \\
\hline

\end{tabular}
\caption{\textbf{Critical points for phantom dark energy model}}
\label{tab:tabl2}
\end{table}
\begin{table}[!htbp]
\renewcommand{\arraystretch}{1.8}  
\setlength{\tabcolsep}{10pt}       
\centering
\begin{tabular}{ |c|c|c|c| } 
\hline
Critical point& $E_2$& $E_3$ & $E_4$ \\
\hline
$A_1$ & 2 & 0 & $\frac{3}{4} (3+x_3 \lambda)$ \\ 
$A_2$ & 0 & 0 & 2 \\
\hline
\end{tabular}
\caption{\textbf{Eigenvalues of the Jacobian matrix evaluated at the critical points of the phantom dark energy model}}
\label{tab:table3}
\end{table}
\begin{figure*}
    \centering
    \begin{subfigure}{0.48\textwidth}
        \centering
        \includegraphics[width=\linewidth]{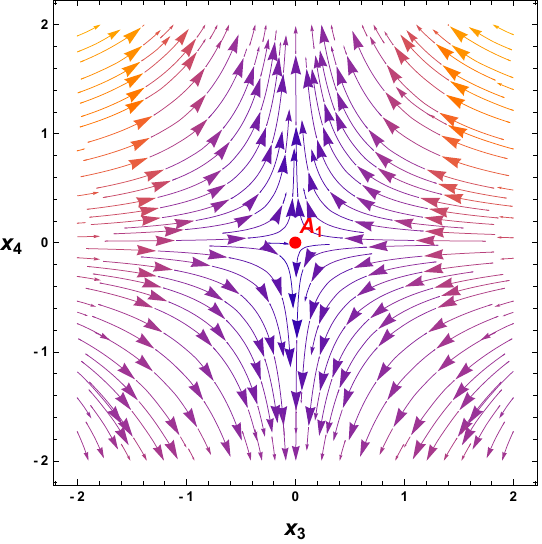}
        \caption{Phase space projection on $x_3-x_4$ plane for $A_1$}
        \label{fig11}
    \end{subfigure}
    \hfill
    \begin{subfigure}{0.48\textwidth}
        \centering
        \includegraphics[width=\linewidth]{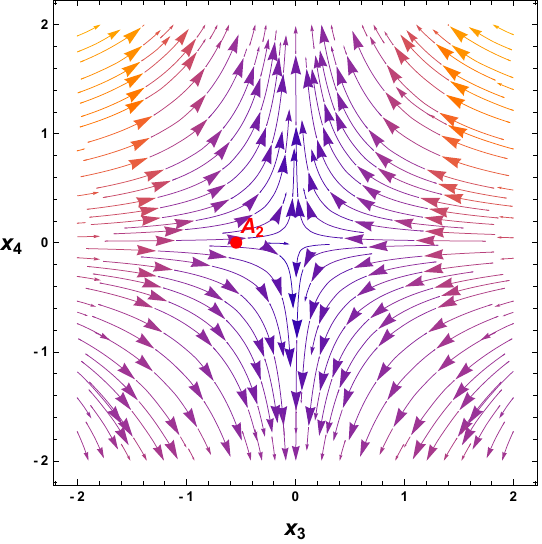}
        \caption{Phase space projection on $x_3-x_4$ plane for $A_2$}
        \label{fig12}
    \end{subfigure}
    \caption{Phase space projections for the critical points $A_1$ and $A_2$ for Case 1 of the phantom dark energy model.}
    \label{fig:phase}
\end{figure*}

\begin{figure*}[htb]
		\centering
		\begin{subfigure}{0.489\textwidth}
			\includegraphics[width=1\textwidth]{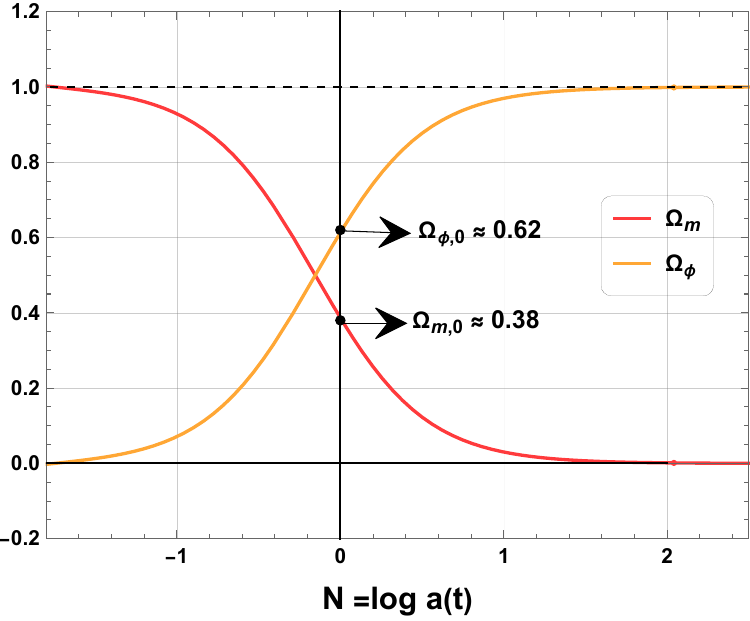}
			\caption{Evolution of matter density parameter $\Omega_m$ and the dark energy density parameter$\Omega_\phi$}
			\label{diagram1a}
		\end{subfigure}
		\hfill
		\begin{subfigure}{0.489\textwidth}
			\includegraphics[width=1\textwidth]{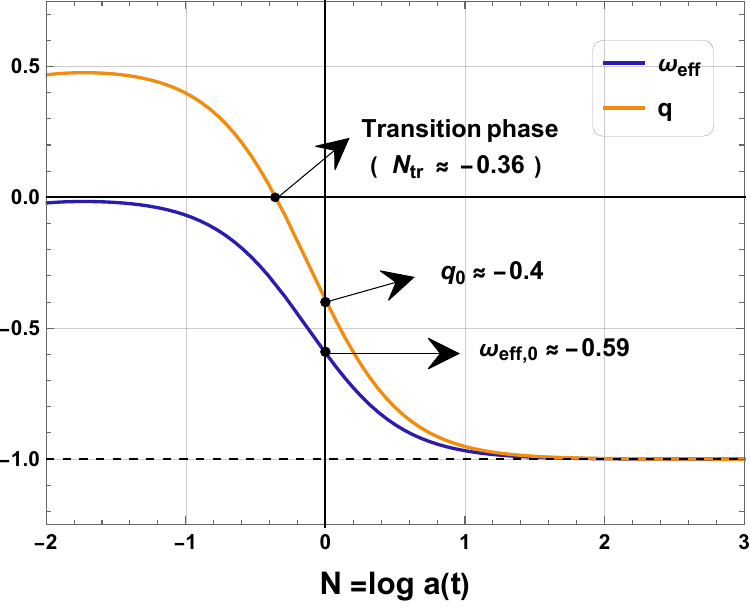}
			\caption{Evolution of the effective Eos parameter $\omega_{eff}$ and the deceleration parameter $q$}
			\label{diagram1b}
		\end{subfigure}
    \caption{Evolution of cosmological parameters corresponding to Case-I of the phantom dark energy framework, where the vertical line  $N=0$ represents the present cosmological epoch and $N>0$ and $N<0$ indicate the future and the past epoch, respectively.}
    \label{diagram1}
    \end{figure*}

\begin{itemize}
    \item[$\bullet$] \textbf{Critical Point $A_1$:} Regarding the critical point $A_1$, cosmological equation-of-state and deceleration parameters values are $\omega_{eff}=0,q=\frac{1}{2}$ respectively. These parameters characterize a matter dominated late-time accelerating phase of the universe. The eigen values of the Jacobian matrix at this critical point is given in Table \ref{tab:table3}. From the Table \ref{tab:table3}, we conclude that the point $A_1$ is an unstable equilibrium point. Fig.[\ref{fig11}] indicating the saddle-like behavior of $A_1$.
    
    \item[$\bullet$] \textbf{Critical Point $A_2$}: At this equilibrium point, the effective equation-of-state parameter vanishes that is $\omega_{eff}=0$ , which indicates a matter dominated universe and the value of the deceleration parameter is $q=\frac{1}{2}$, which represents that the universe is accelerating. Table \ref{tab:table3} provides the eigen values of the Jacobian matrix at this  point. We deduce that the point $A_2$ is an unstable equilibrium point based on Table \ref{tab:table3}. Figure[\ref{fig12}] showing $A_2$'s saddle-like behavior.
\end{itemize}
Through numerical solutions of the dynamical equations with suitably adjusted initial values, we have presented the evolution of background cosmographic parameters in Figure \ref{diagram1}. In Figure \ref{diagram1} , the vertical line $N=0$ indicates the current cosmological epoch, and $N>0$ and $N<0$ indicate the future and past epochs, respectively. As can be seen  in Figure\ref{diagram1a}, corresponding to case-1 of the phantom dark energy framework, the current values of the matter density parameter are obtained as $\Omega_{m,0}\approx0.38$ and the dark energy density $\Omega_{\phi,0}\approx0.62$. These results are compatible with current observational evidence. Also from the evolution curve of the density parameter , it is clear that in the early time the universe is completely dominated by the matter component corresponding to $\Omega_m=1$ and $\Omega_\phi$=0. But through the evolution the dark energy density increases rapidly and consequently at the late time the dark energy will completely dominate the matter sector as $\Omega_m\to0$ and $\Omega_\phi\to1$. Similarly, from the evolution of the effective Eos parameter $\omega_{eff}$ and the deceleration parameter $q$ presented in Figure \ref{diagram1b}, one can study that how the universe evolve through different phases. As it can be seen from Figure \ref{diagram1b}, the universe starts evolving from stiff matter era then it passes through the  radiation era ($\omega_{eff}=\frac{1}{3}$) and matter dominated era ($\omega_{eff}=0$) and quintessence era (-1 $< \omega_{eff}<-\frac{1}{3}$) and finally converges to the de-sitter era ($\omega_{eff}=-1$) in future. The current values of the effective Eos parameter is obtained as $\omega_{eff}=-0.59$ and the value of the deceleration parameter is $q_0=-0.4$, these values satisfies the observational results and indicate the cosmological accleration.    


\subsubsection{Interaction with $Q=\beta a^2(t) \rho_m \dot{\phi}$ }
In this case, we select the interaction term as $Q=3\rho_{\phi} H$. The consecutive equations becomes: \begin{align}
    &\dot{\rho_{\phi}}+3H(\rho_{\phi}+p_{\phi})=-\beta a^2(t) \rho_m \dot{\phi},
   \\ &\dot{\rho_{\phi}}+3H \rho_{\phi}=\beta a^2(t) \rho_m \dot{\phi}
\end{align} And the corresponding Modified Klein-Gordan equation becomes\begin{equation}
    \ddot{\phi}=\lambda V-3H\dot{\phi}+\beta a^2(t) \rho_m \dot{\phi}
\end{equation}
\\Using the dimensionless variables (\ref{e17}), we get the dynamical systems for this case are as follows:
\begin{align}
    & \frac{dx_2}{dN}=\frac{1}{3}[3\lambda x_2 x_3 + 6x_2(\frac{3}{2}-\frac{3}{2} x_2 -\frac{1}{4} x_3^2 x_4)]\\
    & \frac{dx_3}{dN}=\frac{3\lambda x_2}{x_4}-3x_3+3 \beta (1-x_2+\frac{1}{6} x_3^2 x_4) \nonumber\\
    &\qquad-x_3(-\frac{1}{2}+\frac{3}{2} x_2+\frac{1}{4} x_3^2 x_4)\\
    & \frac{dx_4}{dN}=2x_4
\end{align}
\begin{table}[!htbp]
\centering
\label{tab:table4}

\large   

\renewcommand{\arraystretch}{1.8}  
\setlength{\tabcolsep}{10pt}       

\begin{tabular}{|c|c|c|c|}
\hline
Critical point  & $x_2$ & $x_3$ & $x_4$  \\
\hline

$C_1$ & 0 & $\frac{6\beta}{5}$ & 0  \\

\hline

\end{tabular}
\caption{\textbf{Critical points for phantom dark energy model with interaction}}
\end{table}
\begin{table}[!htbp]
\renewcommand{\arraystretch}{1.8}  
\setlength{\tabcolsep}{10pt}       
\centering
\begin{tabular}{ |c|c|c|c| } 
\hline
Critical point& $E_2$& $E_3$ & $E_4$ \\
\hline
$C_1$ & 2 & 0 & $0$ \\ 
\hline
\end{tabular}
\caption{\textbf{Eigen values of Jacobian matrix at critical points for phantom dark energy model with interaction}}
\label{tab:table5}
\end{table}
\begin{figure}
    \centering
    \includegraphics[width=1.0\linewidth]{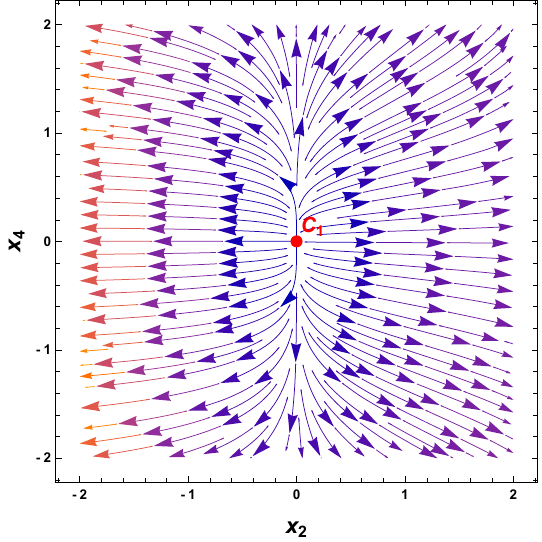}
    \caption{Phase space projection on $x_2-x_4$ plane for $C_1$ for Case 2 of the phantom dark energy model.}
    \label{fig3}
\end{figure}
\begin{itemize}

    \item[$\bullet$] \textbf{Critical Point $C_1$:} Regarding the critical point $A_1$, the values of EoS parameters and deceleration parameter are $\omega_{eff}=0$ and $q=\frac{1}{2}$ respectively. These values represents an accelerating universe. From Table \ref{tab:table5}, we directly conclude that the point $C_1$ is a non-hyperbolic unstable critical point. Also Fig [\ref{fig3}] indicates the instability behavior of $C_1$.
\end{itemize}
The numerical evolution of the background cosmographic parameters corresponding to case-II of phantom dark energy framework is presented in Figure\ref{diagram2}. The present values of the density parameters corresponding to  case-II of phantom dark energy framework are $\Omega_{m,0}\approx0.29$ and $\Omega_{\phi,0}\approx0.71$, respectively. The current value of the effective EoS parameter is obtained as $\omega_{eff}=-0.74$, which represents that our universe is in the quintessence regime in the present epoch. The present value of the deceleration parameter corresponding to  case-II of phantom dark energy framework is $q_0=-0.6$. This negative value of the deceleration parameter indicates the accelerating expansion that our universe is going through.
\begin{figure*}[htb]
		\centering
		\begin{subfigure}{0.489\textwidth}
			\includegraphics[width=1\textwidth]{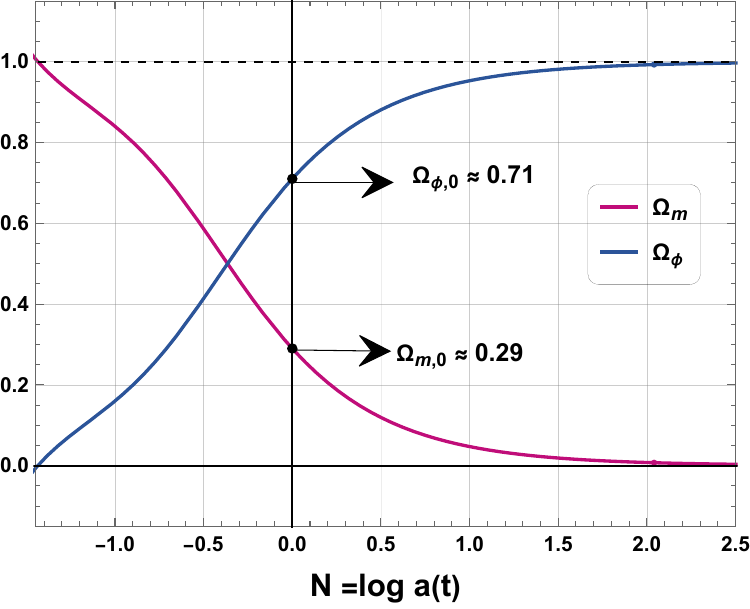}
			\caption{Evolution of matter density parameter $\Omega_m$ and the dark energy density parameter$\Omega_\phi$}
			\label{diagram2a}
		\end{subfigure}
		\hfill
		\begin{subfigure}{0.489\textwidth}
			\includegraphics[width=1\textwidth]{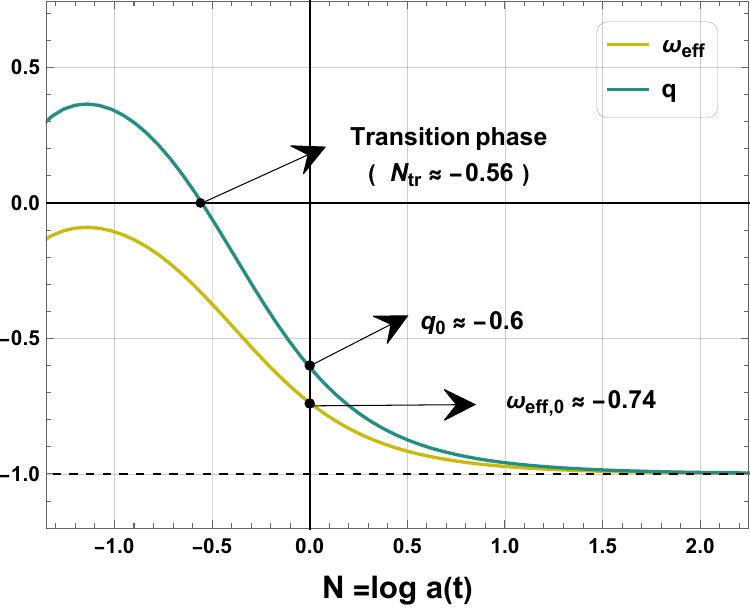}
			\caption{Evolution of the effective Eos parameter $\omega_{eff}$ and the deceleration parameter $q$}
			\label{diagram2b}
		\end{subfigure}
    \caption{Evolution of cosmological parameters corresponding to Case-II of phantom dark energy framework, where the vertical line  $N=0$ represents the present cosmological epoch and $N>0$ and $N<0$ indicates the future and the past epoch respectively}
    \label{diagram2}
    \end{figure*}


\subsection{Dynamical systems analysis for Hessence Model on AFRW}
In this subsection, we investigate the dynamical behavior of the Hessence dark energy model in an AFRW universe under both non-interacting and interacting frameworks. In the interacting scenario, the coupling between dark matter and the Hessence field is characterized by the interaction term ($Q=\beta a^2(t)\rho_m\dot{\phi}$).
\subsubsection{Non-interaction $Q=0$}
 
To discuss the dynamical system, the following auxiliary variables must be introduced:\begin{align} \label{e39}
    &x_1=\frac{a \sqrt{\rho_m}}{\sqrt{3} H},x_2=\frac{a\dot{\phi}}{\sqrt{6}H},x_3=\frac{Q}{\sqrt{6}Ha^3 \phi},\nonumber\\&x_4=\frac{a\sqrt{V}}{\sqrt{3} H},x_5=\frac{\sqrt{6}}{a\phi},x_6=a
\end{align}
The potential $V(\phi)$ is defined as $V(\phi)=e^{\lambda \phi}$. Using the above transformations (\ref{e39}), the equation (\ref{e15}) becomes \begin{equation} \label{e40}
    x_1^2+x_2^2-x_3^2+x_4^2=1
\end{equation} And we have the expression of Hubble parameter and it's derivative as :\begin{equation}\label{e41}
    \frac{\dot{H}}{H^2}=1-\frac{3}{2} x_1^2-3x_2^2+x_3^2+2x_3^2x_6^2
\end{equation}
Also using the transformation (\ref{e39}), we have the expressions of EoS parameter $\omega_{eff}$ and the deceleration parameter $q_h$ as follows :  \begin{align}
   & \omega_{eff}=-1-\frac{2}{3}(-\frac{3}{2} x_1^2-3x_2^2+2x_3^2x_6^2+x_3^2)
    \\ & q_h=\frac{3}{2} x_1^2+3x_2^2-2x_3^2x_6^2-x_3^2-1
\end{align}

 The modified Klein-Gordan equation becomes:\begin{equation}\label{e42}
    \ddot{\phi}+3H\dot{\phi} +\frac{Q^2}{a^6 \phi^3}+V_{,\phi}=0
\end{equation} And the expression of matter density and dark energy density for Hessence model are \begin{align}
    & \Omega_{m}=x_1^2\\
    & \omega_{eff}=x_2^2-x_3^2 x_6^2+x_4^2
\end{align}
Differentiating the variables defined in (\ref{e39}) with respect to $N$ and using the conservative equation, we get the following autonomous dynamical systems:\begin{align} 
    & \label{e43}\frac{dx_1}{dN}=-x_1(\frac{3}{2}-\frac{3}{2}x_1^2 -3x_2^2+x_3^2+2x_3^2x_6^2)\\
     &\label{e44} \frac{dx_2}{dN}=-3x_2-x_3^2 x_5 x_6^2-\frac{3\lambda}{\sqrt{6}} \frac{(1+x_3^2-x_1^2-x_2^2)}{x_6} \nonumber\\& +x_2(\frac{3}{2}x_1^2 +3x_2^2-x_3^2-2x_3^2x_6^2)\\
     & \frac{dx_3}{dN}=-x_3(4-\frac{3}{2} x_1^2-3x_2^2+x_3^2+2x_3^2x_6^2+x_2x_5)\\
     & \frac{dx_5}{dN}=-\sqrt{6} x_5 (1+x_2 x_5)\\
     & \frac{dx_6}{dN}=x_6
\end{align}

\begin{table}[!htbp]
\centering
\label{tab:table6}

\large   

\renewcommand{\arraystretch}{1.8}  
\setlength{\tabcolsep}{7pt}       

\begin{tabular}{|c|c|c|c|c|c|}
\hline
Critical point  & $x_1$ & $x_2$ & $x_3$ & $x_5$ & $x_6$ \\
\hline

$M_1$ & -1 & 0 & 0 &0&0 \\

$M_2$ & 0 & -1 & 0&0&0 \\
$M_3$ & 0&-1&0&1&0\\
$M_4$& 0&1&0&-1&0\\
$M_5$& 0&1&0&0&0\\
$M_{6\pm}$& 0&$\pm \sqrt{\frac{3}{2}}$& $\pm\frac{1}{\sqrt{2}}$ &0&0\\
$M_7$& 1&0&0&0&0\\
\hline

\end{tabular}
\caption{\textbf{Critical points for Hessence model without interaction}}
\end{table}
\begin{table}[!htbp]
\renewcommand{\arraystretch}{1.8}  
\setlength{\tabcolsep}{7pt}       
\centering
\begin{tabular}{ |c|c|c|c|c|c|} 
\hline
Critical point& $E_1$ & $E_2$& $E_3$ & $E_5$ &$E_6$ \\
\hline
$M_1$ & -3&3& $-\frac{5}{2}$&$-\sqrt{6}$&1 \\ 
$M_2$ & -3&$-\sqrt{6}$& $\frac{3}{2}$&-1&1  \\
$M_3$ & -3&$\sqrt{6}$& $\frac{3}{2}$&1&0  \\
$M_4$ & -3&$\sqrt{6}$& $\frac{3}{2}$&1&0  \\
$M_5$ & -3&$-\sqrt{6}$& $\frac{3}{2}$&-1&1  \\
$M_{6\pm}$ & -3&$\frac{5}{2}$& $-\sqrt{6}$&-1&1  \\
$M_7$ & -3&3& $-\frac{5}{2}$&$-\sqrt{6}$&1  \\
\hline
\end{tabular}
\caption{\textbf{Eigen values of Jacobian matrix at critical points for Hessence model without interaction}}
\label{tab:table7}
\end{table}
\begin{figure*}[htbp]
    \centering

    \begin{subfigure}{0.24\textwidth}
        \centering
        \includegraphics[width=\linewidth]{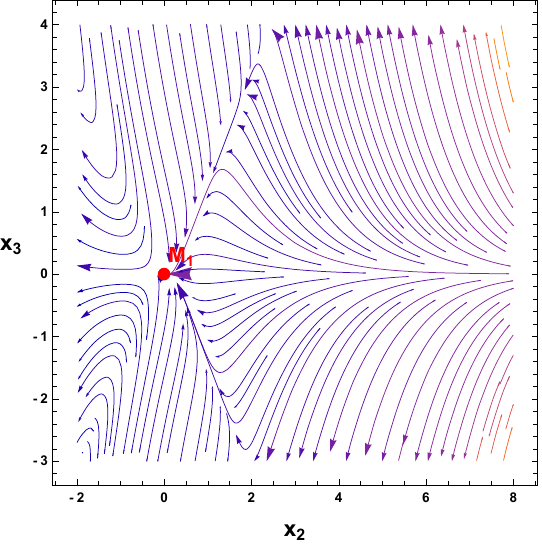}
        \caption{Phase space projection on $x_2-x_3$ plane for $M_1$}
        \label{fig4}
    \end{subfigure}
    \hfill
    \begin{subfigure}{0.24\textwidth}
        \centering
        \includegraphics[width=\linewidth]{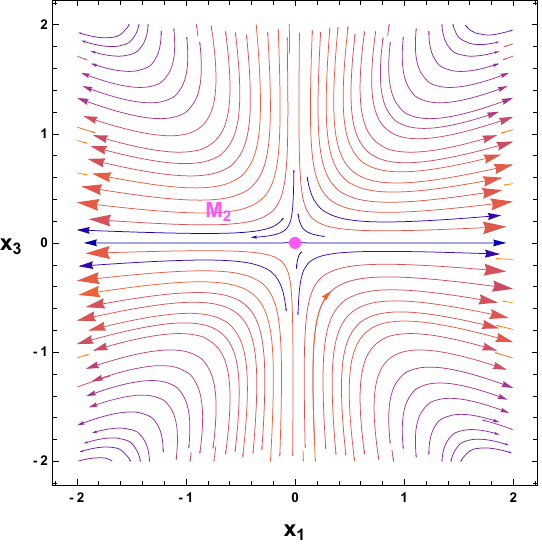}
        \caption{Phase space projection on $x_1-x_3$ plane for $M_2$}
        \label{fig5}
    \end{subfigure}
    \hfill
    \begin{subfigure}{0.24\textwidth}
        \centering
        \includegraphics[width=\linewidth]{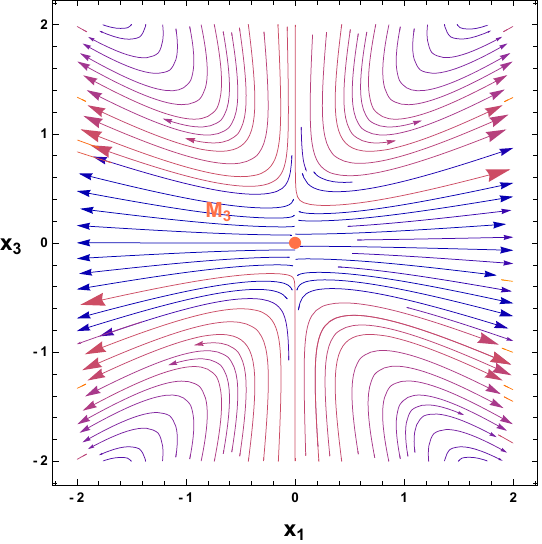}
        \caption{Phase space projection on $x_1-x_3$ plane for $M_3$}
        \label{fig6}
    \end{subfigure}
    \hfill
    \begin{subfigure}{0.24\textwidth}
        \centering
        \includegraphics[width=\linewidth]{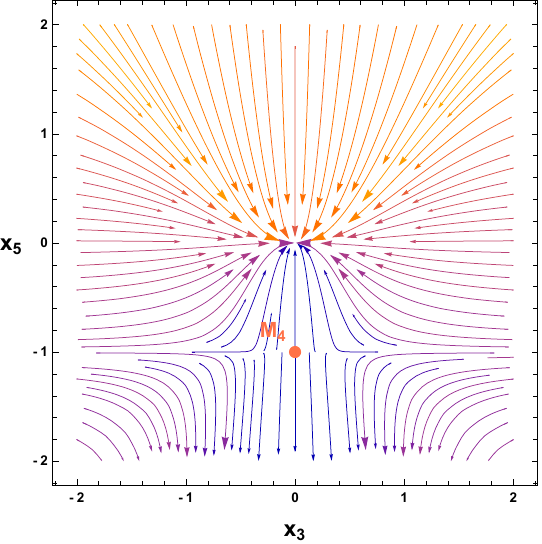}
        \caption{Phase space projection on $x_3-x_5$ plane for $M_4$}
        \label{fig7}
    \end{subfigure}

    \vspace{0.4cm}

    \begin{subfigure}{0.32\textwidth}
        \centering
        \includegraphics[width=\linewidth]{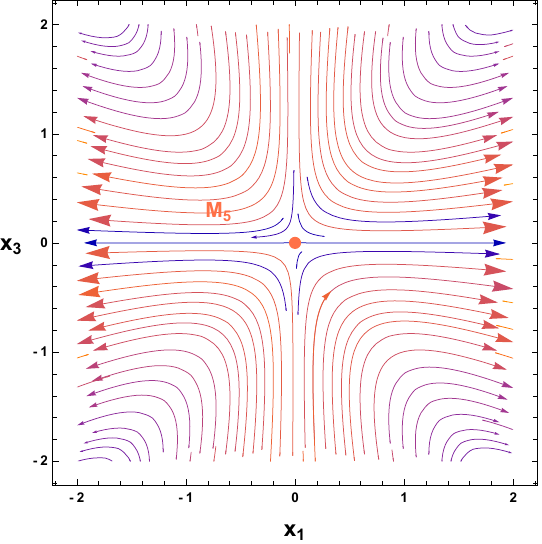}
        \caption{Phase space projection on $x_1-x_3$ plane for $M_5$}
        \label{fig8}
    \end{subfigure}
    \hfill
    \begin{subfigure}{0.32\textwidth}
        \centering
        \includegraphics[width=\linewidth]{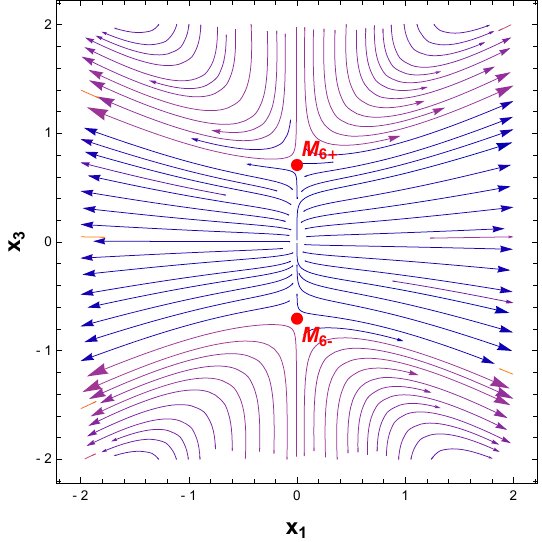}
        \caption{Phase space projection on $x_1-x_3$ plane for $M_{6\pm}$}
        \label{fig9}
    \end{subfigure}
    \hfill
    \begin{subfigure}{0.32\textwidth}
        \centering
        \includegraphics[width=\linewidth]{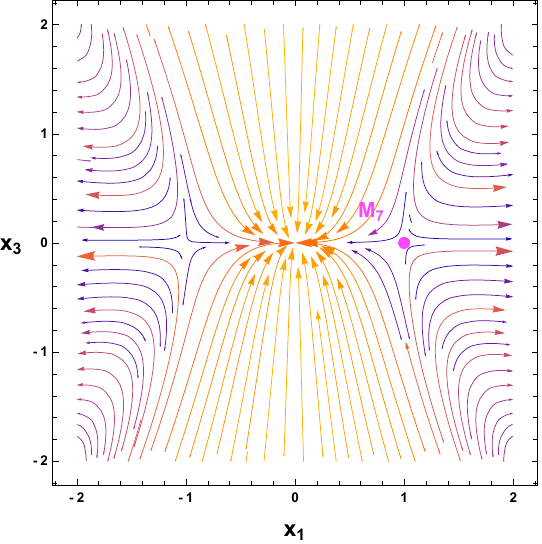}
        \caption{Phase space projection on $x_1-x_3$ plane for $M_7$}
        \label{fig10}
    \end{subfigure}

    \caption{Phase space projections for the critical points $M_1$, $M_2$, $M_3$, $M_4$, $M_5$, $M_{6\pm}$, and $M_7$ for Case 1 of the Hessence model.}
    \label{fig:phase_M}
\end{figure*}
\begin{itemize}

    \item[$\bullet$] \textbf{Critical Point $M_1$:} The cosmological solution associated with $M_1$ explains matter dominated universe, since $\omega_{eff}=0$ and $q_h=\frac{1}{2}$ means the expansion of the universe is actively accelerating. The eigen values of the Jacobian matrix corresponding to the critical point $M_1$ are given in Table \ref{tab:table7}. From the Table \ref{tab:table7}, we have seen the eigen values corresponding to $M_1$ are two positive and three negative. So, from that we conclude that $M_1$ is a hyperbolic saddle equilibrium point. Also, from fig.[\ref{fig4}], showing the trajectory behavior near the critical point $M_1$.

\item[$\bullet$] \textbf{Critical Point $M_2$:} For the equilibrium point $M_2$, we have $\omega_{eff}=1,q_h=2$. These figures point to a cosmos dominated by  dominated by stiff matter that is uniformly slowing down. For this critical point, the corresponding eigen values are given in Table \ref{tab:table7}, it shown that two eigen values are positive and three are negative. So $M_2$ is a hyperbolic saddle critical point. Also Fig.[\ref{fig5}] indicating the saddle-like behavior of $M_2$.   

 \item[$\bullet$] \textbf{Critical Point $M_3$:} In case of the critical point $M_3$, the values of the effective state parameter and deceleration parameter are $\omega_{eff}=1,q_h=2$ respectively. The eigen values corresponding to $M_3$ given in Table \ref{tab:table7}, which showing that it appears both positive, negative and zero eigen values, so $M_3$ is is a saddle critical point. Also from Figure [\ref{fig6}], it easily understand that the saddle behavior at this critical point as some trajectories move away from these point and some are attracted.

\item[$\bullet$] \textbf{Critical Point $M_4$:} At the critical point $M_4$, the values of the effective state parameter and deceleration parameter are $\omega_{eff}=1,q_h=2$ respectively. These numbers suggest a uniformly decelerating universe dominated by stiff stuff. The eigen values of the Jacobian matrix at $M_4$ are given in Table \ref{tab:table7}, from that we conclude that $M_4$ is a saddle point. Also, figure [\ref{fig7}] show the saddle-type behavior, which indicates instability.

\item[$\bullet$] \textbf{Critical Point $M_5$:}At $M_5$, we have the values of EoS and deceleration parameters are $\omega_{eff}=1,q_h=2$ respectively. From Table \ref{tab:table7}, it is shown that some eigen values of $M_5$ are positive and some are negative, so the point $M_5$ is saddle equilibrium point. Also Fig [\ref{fig8}], indicates that the point $M_5$ is a saddle critical point.
 \item[$\bullet$] \textbf{Critical Point $M_6\pm$:} For these equilibrium points, we get $\omega_{eff}=\frac{5}{3},q_h=3$. The eigen values corresponding to $M_5$ given in Table \ref{tab:table7}, which indicates that the points are unstable. From Fig [\ref{fig9}], the phase-space analysis shows the instability behavior of $M_6\pm$.

 \item[$\bullet$] \textbf{Critical Point $M_7$:} For the critical point $M_7$, the values of the EoS and the deceleration parameter are $\omega_{eff}=0,q_h=\frac{1}{2}$ respectively. These parameters describe a matter-dominated universe experiencing accelerated expansion. The Jacobian matrix's eigenvalues at these equilibrium points are given in Table \ref{tab:table7}. From  Table \ref{tab:table7}, We get to the conclusion that $M_7$ is a saddle equilibrium point. Fig [\ref{fig10}], also shows the instability behavior.
\end{itemize}
The evolution of cosmographic parameters corresponding to the non-interacting hessence scenario is presented in Figure\ref{diagram3}. As can be visualized from Figure\ref{diagram3a}, the present values of dark energy density are $\omega_{eff}\approx0.74$, and the matter density is $\Omega_m\approx0.26$. The evolution of density parameters indicates a completely dark energy-dominated late-time scenario in the non-interacting hessence framework. From Figure\ref{diagram3b}, one can note that the current value of the effective EoS parameter is obtained as $\omega_{eff}=-0.68$, indicating that our universe currently is in the quintessence regime. However, at late times the dark energy mimics the cosmological constant behavior corresponding to $\omega_{eff}\to1$. The value of the deceleration parameter is calculated as $q=-0.5$. This negative value successfully satisfies observational results and represents an accelerated expansion. 
\begin{figure*}[htb]
		\centering
		\begin{subfigure}{0.489\textwidth}
			\includegraphics[width=1\textwidth]{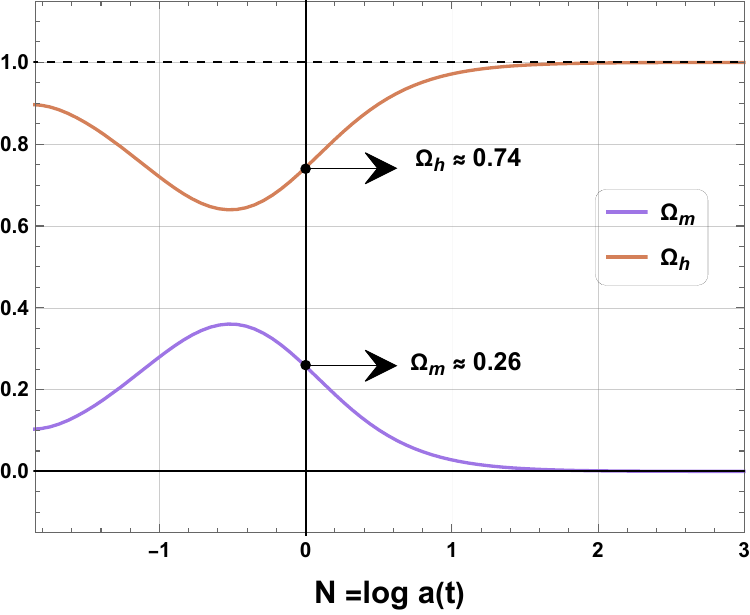}
			\caption{Evolution of matter density parameter $\Omega_m$ and the dark energy density parameter$\omega_{eff}$}
			\label{diagram3a}
		\end{subfigure}
		\hfill
		\begin{subfigure}{0.489\textwidth}
			\includegraphics[width=1\textwidth]{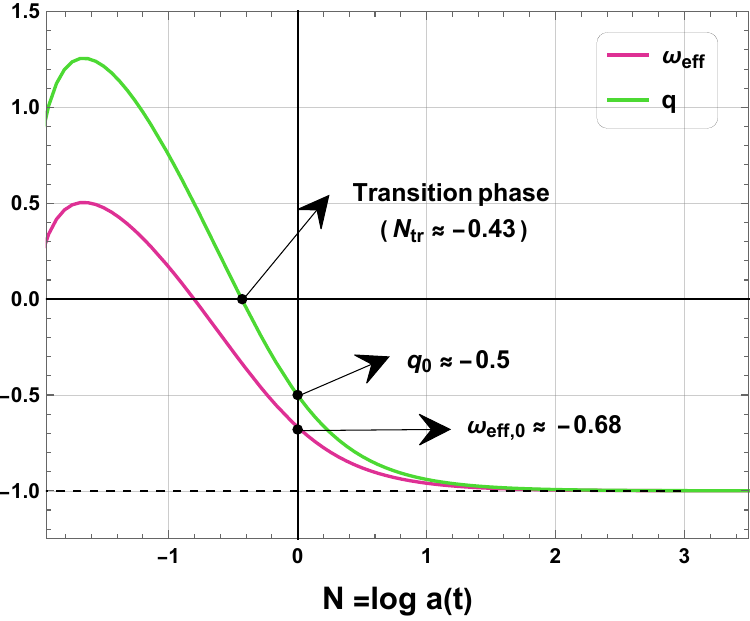}
			\caption{Evolution of the effective Eos parameter $\omega_{eff}$ and the deceleration parameter $q$}
			\label{diagram3b}
		\end{subfigure}
    \caption{Evolution of cosmological parameters corresponding to Case-I of hessence dark energy, where the vertical line  $N=0$ represents the present cosmological epoch and $N>0$ and $N<0$ indicates the future and the past epoch respectively}
    \label{diagram3}
    \end{figure*}

\subsubsection{Interaction with $Q=\beta a^2(t) \rho_m \dot{\phi}$ }
In this case, we choose the interaction term as $Q= \beta a^2(t) \rho_m \dot{\phi}$. Then the consecutive equation becomes 
\begin{align}
    &\dot{\rho_h}+3H(\rho_h+p_h)=-\beta a^2(t) \rho_m \dot{\phi},
   \\ &\dot{\rho_m}+3H \rho_m=\beta a^2(t) \rho_m \dot{\phi} 
\end{align}
And we have the Modified Klein Gordan equation as below:
\begin{equation}
    \ddot{\phi}=-\beta a^2(t) \rho_m-\frac{Q^2}{a^6(t) \phi^3}-V_{,\phi}-3H\dot{\phi}
\end{equation} 
We used the same dimensionless auxiliary variables from (\ref{e39}) to formulate the autonomous dynamical systems. The dynamical systems are given in below:
\begin{eqnarray}
\frac{dx_1}{dN}&=&
\frac{\beta\sqrt{6}}{2}\,x_1x_2x_6
-x_1\left(1-\frac{3x_1^2}{2}-3x_2^2+x_3^2+2x_3^2x_6^2\right)\nonumber\\
&& -\frac{1}{2}x_1\\
\frac{dx_2}{dN} &=& \frac{x_6}{\sqrt{6}}
\Bigg[
-3\beta x_1^2
-\sqrt{6}\,x_6x_3^2x_5
-\frac{3\lambda\left(1+x_3^2-x_1^2-x_2^2\right)}{x_6^2}\nonumber\\
&& -\frac{3\sqrt{6}\,x_2}{x_6}
\Bigg]+x_2\left(
\frac{3x_1^2}{2}
+3x_2^2
-x_3^2
-2x_3^2x_6^2
\right)\\
\frac{dx_3}{dN} &=& -x_3\left(
4-\frac{3x_1^2}{2}
-3x_2^2
+x_3^2
+2x_3^2x_6^2
+x_2x_5
\right).\\
\frac{dx_5}{dN} &=& -\sqrt{6}\,x_5\left(1+x_2x_5\right)\\
\frac{dx_6}{dN} &=& x_6.
\end{eqnarray}

\begin{table}
\centering
\label{tab:table8}

\large   

\renewcommand{\arraystretch}{1.6}  
\setlength{\tabcolsep}{6pt}       

\begin{tabular}{|c|c|c|c|c|c|}
\hline
Critical point  & $x_1$ & $x_2$ & $x_3$ & $x_5$ & $x_6$ \\
\hline

$P_{1\pm}$ & $\pm 1$ & 0 & 0 &0&0 \\

$P_{2\pm}$ & 0 & $\pm 1 $& 0&0&0 \\
$P_{3\pm}$ & 0&$\pm 1$&0&$\mp 1$&0\\
$P_{4\pm}$& 0&$\pm \sqrt{\frac{3}{2}}$&$\pm \frac{1}{\sqrt{2}}$&0&0\\
\hline

\end{tabular}
\caption{\textbf{Critical points for Hessence model with interaction}}
\end{table}

\begin{table}
\centering

\large   

\renewcommand{\arraystretch}{1.6}  
\setlength{\tabcolsep}{6pt}       

\begin{tabular}{|c|c|c|c|c|c|}
\hline
Critical point& $E_1$ & $E_2$& $E_3$ & $E_5$ &$E_6$ \\
\hline

$P_{1\pm}$ & -3 & 3& $-\frac{5}{2}$ & $-\sqrt{6}$ & 1\\

$P_{2\pm}$ & -3& $-\sqrt{6}$ &$\frac{3}{2}$& -1&1\\
$P_{3\pm}$ & -3& $\sqrt{6}$ &$\frac{3}{2}$& 1&0\\
$P_{4\pm}$& -3&$\frac{5}{2}$&$-\sqrt{6}$&-1&1\\
\hline

\end{tabular}
\caption{\textbf{Eigen values of the Jacobian matrix for Hessence model with interaction}}
\label{tab:table9}
\end{table}
\begin{figure*}[t]
    \centering

    \begin{subfigure}{0.48\textwidth}
        \centering
        \includegraphics[width=\linewidth]{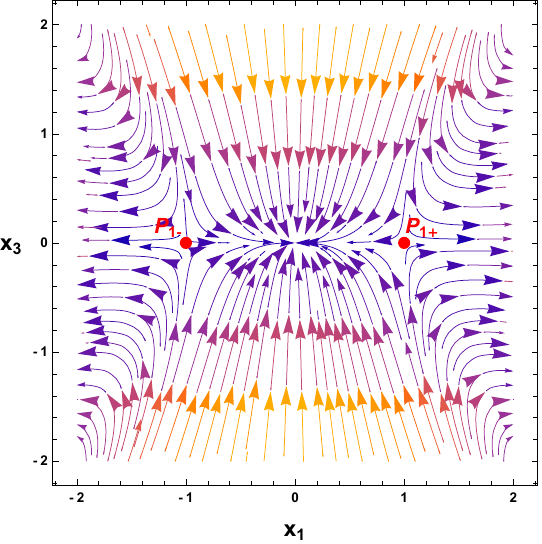}
        \caption{Phase space projection on $x_1-x_3$ plane for $P_1\pm$}
        \label{fig13}
    \end{subfigure}
    \hfill
    \begin{subfigure}{0.48\textwidth}
        \centering
        \includegraphics[width=\linewidth]{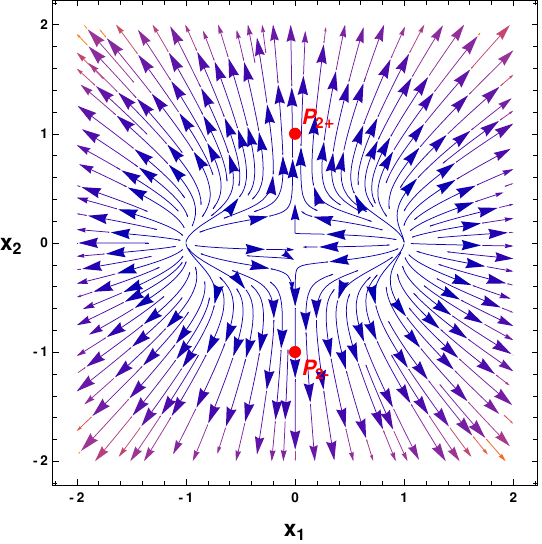}
        \caption{Phase space projection on $x_1-x_2$ plane for $P_2\pm$}
        \label{fig14}
    \end{subfigure}

    \vspace{0.4cm}

    \begin{subfigure}{0.48\textwidth}
        \centering
        \includegraphics[width=\linewidth]{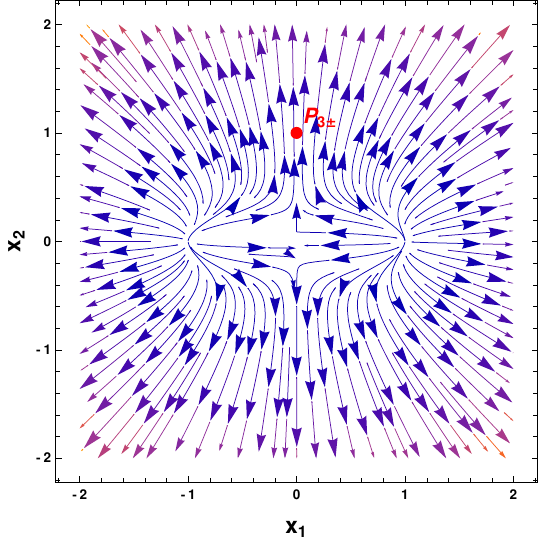}
        \caption{Phase space projection on $x_1-x_2$ plane for $P_3\pm$}
        \label{fig15}
    \end{subfigure}
    \hfill
    \begin{subfigure}{0.48\textwidth}
        \centering
        \includegraphics[width=\linewidth]{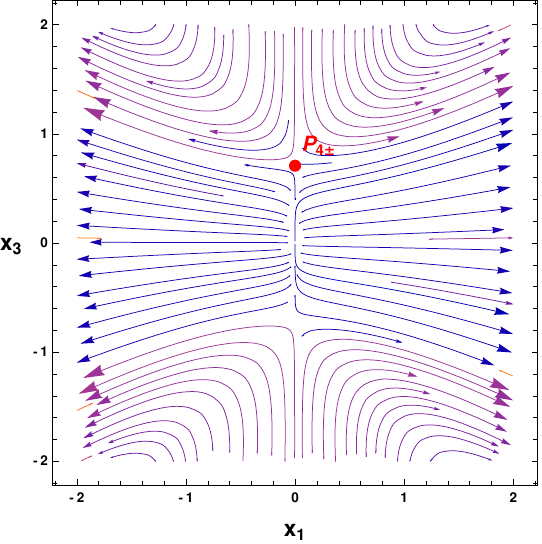}
        \caption{Phase space projection on $x_1-x_3$ plane for $P_4\pm$}
        \label{fig16}
    \end{subfigure}
\caption{Phase space projections for the critical points $P_{1\pm}$, $P_{2\pm}$, $P_{3\pm}$, and $P_{4\pm}$ for interacting case of the Hessence model.}
\end{figure*}

\begin{figure*}[htb]
 		\centering
 		\begin{subfigure}{0.489\textwidth}
 			\includegraphics[width=1\textwidth]{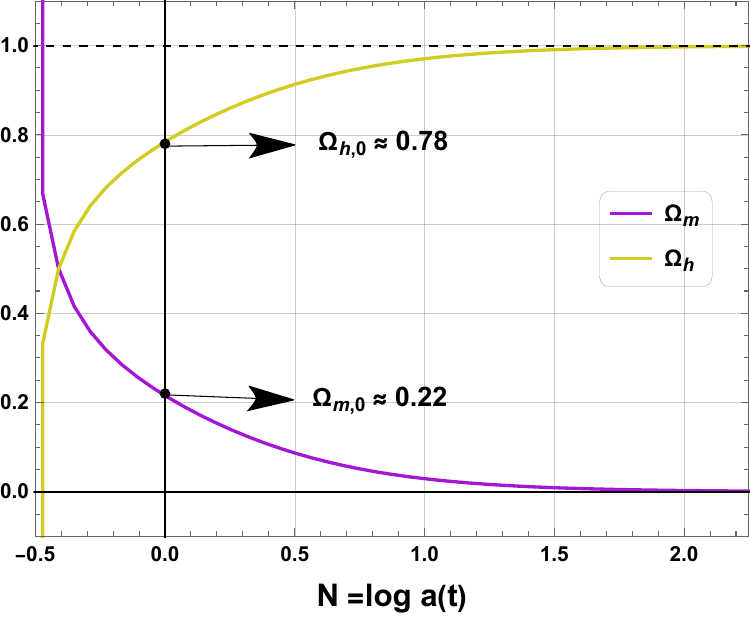}
 			\caption{Evolution of matter density parameter $\Omega_m$ and the dark energy density parameter$\omega_{eff}$}
 			\label{diagram4a}
 		\end{subfigure}
 		\hfill
 		\begin{subfigure}{0.489\textwidth}
			\includegraphics[width=1\textwidth]{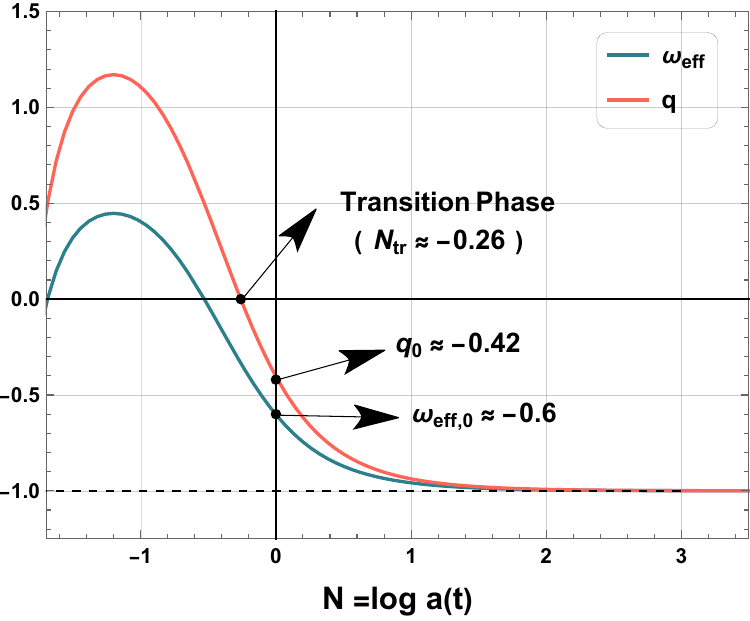}
 			\caption{Evolution of the effective Eos parameter $\omega_{eff}$ and the deceleration parameter $q$}
 			\label{diagram4b}
 		\end{subfigure}
     \caption{Evolution of the cosmological parameters for Case II of the Hessence dark energy model, with \(N=0\) denoting the present epoch, while \(N>0\) and \(N<0\) correspond to the future and past cosmic epochs, respectively}
     \label{diagram4}
     \end{figure*}

\begin{itemize}
    \item[$\bullet$] \textbf{Critical Point $P_{1\pm}$:} For these critical points, we have the values of EoS parameter and deceleration parameter are $\omega_{eff}=0, q_h=\frac{1}{2}$, which indicates a universe undergoing accelerated expansion. The Jacobian matrix's eigen values at these equilibrium points are given in Table \ref{tab:table9}. From Table \ref{tab:table9}, we conclude that the points $P_{1\pm}$ are saddle equilibrium points as they contain atleast one positive eigen value, meaning any slight perturbation will cause the system to diverge away from equilibrium over time. Also from Fig.[\ref{fig13}], it is clear that some directions nearby trajectories move towards the critical point and some trajectories move away from the point so, it show a saddle-type behavior.
    
    \item[$\bullet$] \textbf{Critical Point $P_{2\pm}$:} At these equilibrium points, the values of EoS and deceleration parameters are $\omega_{eff}=1, q_h=2$. These numbers suggest a uniformly decelerating universe. The eigen values of Jacobian matrix at  $P_{2\pm}$ are given in Table \ref{tab:table9}. From Table \ref{tab:table9}, we conclude that  $P_{2\pm}$ are saddle critical points. Fig.[\ref{fig14}] indicates instability behavior of $P_{2\pm}$.

    \item[$\bullet$] \textbf{Critical Point $P_{3\pm}$:} Regarding the critical points $P_{3\pm}$, we get the EoS and deceleration parameters values are $\omega_{eff}=1, q_h=2$. These values indicate that it is decelerating uniformly. From Table \ref{tab:table9}, the eigenvalues of the Jacobian matrix indicate an unstable saddle equilibrium points. The instability behavior of $P_{3\pm}$ is shown in Fig.[\ref{fig15}].
    
    \item[$\bullet$] \textbf{Critical Point $P_{4\pm}$:} In the case of the critical points $P_{4\pm}$ we have, $\omega_{eff}=\frac{5}{3}, q_h=3$. These values indicate a highly stiff, rapidly decelerating universe dominated by an exotic or non-relativistic matter component. From Table \ref{tab:table9}, the eigenvalues of the Jacobian matrix indicate that the points $P_{4\pm}$ are an unstable saddle equilibrium points. Fig.[\ref{fig16}] shows $P_{4\pm}$'s instability behavior.
\end{itemize}
In Figure \ref{diagram4}, we present the evolution of the cosmographic parameter for the interacting hessence scenario. From Figure \ref{diagram4a}, one can note that the present values of density parameters are evaluated as $\Omega_{h,0}\approx0.78$ and $\Omega_{m,0}\approx0.22$ respectively. These values are compatible with observational evidence and indicate that dark energy dominates the matter sector in the present epoch. Also, the evolution suggests complete domination by dark energy in the future. On the other hand, the evolution of effective Eos parameter $\omega_{eff}$ and the deceleration parameter presented in Figure \ref{diagram4b}, illustrate the cosmological evolution through different phases. The Eos parameter indicates that our universe starts evolving from the decelerated matter era corresponding to $\omega_{eff}=0$ and $q<0$. Then the dark energy trigges the accleration and universe evolves through the quintessence regime corresponding to $-1<\omega_{eff}<-\frac{1}{3}$ and $q<0$. The present values of these parameters are $\omega_{eff,0}\approx-0.6$ and $q_0\approx-0.42$ respectively, indicating the universe is currently in an accelerated quintessence phase. In the late time, $\omega_{eff}\to-1$ and $q\to1$, indicating the de-sitter type evolution , where the dark energy behaves as a cosmological constant.  

\section{Conclusions}\label{conclu}
In this study, we investigated the cosmological dynamics of phantom dark energy model and hessence dark energy model in the framework of the amended Friedmann–Robertson–Walker (FRW) universe. The analysis was carried out for both non-interacting and interacting scenarios to examine the influence of the interaction on the cosmological evolution of the universe. Using appropriate dimensionless variables, the related autonomous dynamical system was built once the amended field equations were developed. The system's critical points were found, and their stability was examined using the Jacobian matrix's eigenvalues, enabling the identification of many cosmological phases. \\
\vspace{0.3 cm} In section \ref{sec5}, we discussed the formulation of dynamical systems for phantom dark energy and Hessence dark energy models on AFRW. The critical points of each autonomous system were obtained, and their stability properties were examined by the eigen values of the Jacobian matrix's together with phase space analysis. The results demonstrate that every model undergoes specific cosmological phases, corresponding respectively to eras where matter and dark energy are dominant. The critical points $A_1$ and $A_2$ for phantom dark energy model without interacting case represent an accelerated expansion of a matter-dominated universe. Also for the phantom dark energy model with interaction $Q= \beta a^2(t) \rho_m \dot{\phi}$, the critical point $C_1$ represent a matter dominated accelerating expansion of the universe. \\ The results of the dynamical systems analysis for the Hessence model without an interaction term show that, according to the values of the equation-of-state (EoS) parameter and the deceleration parameter, the critical points $M_2,M_3,M_4,M_5$ correspond to a uniformly decelerating universe dominated by stiff matter. And the critical points $M_1, M_7$ indicate an accelerating expansion of a matter-dominated universe. For the case of Hessence model with interaction $Q= \beta a^2(t) \rho_m \dot{\phi}$, the critical points $P_{1\pm}$ show an accelerating expansion of the universe. 
\\ 
\vspace{0.3 cm} In section \ref{sect4}, we have described the methodology and data description of Hubble parameter (OHD) and Baryon Acoustic Oscillation (BAO) and in the subsection \ref{subsecE} we have calculated the Hubble functions for both models. Hubble parameter (OHD) and Baryon Acoustic Oscillation (BAO) observations were used to restrict the free cosmological parameters using a Markov Chain Monte Carlo (MCMC) analysis in order to evaluate the model's observational viability. The statistical analysis's best-fit values and confidence intervals demonstrate that, within the permitted parameter space, the model is consistent with the available observational data.\\ Overall, the findings indicate that the universe undergoes an accelerated expansion. The dynamical system analysis identifies physically relevant stable solutions, while the observational constraints demonstrate that the model can successfully reproduce the current expansion history of the universe.

\vspace{0.6 cm}
\section*{Declaration of competing interest} The authors declare that there are no financial or personal relationships that may have influenced the research presented in this article.

\vspace{0.6 cm}
\section*{Acknowledgments} MD is thankful for the Institute Fellowship (JRF) from IIEST, Shibpur, India.\\ RM is thankful to UGC, Govt. of India, for providing Senior Research Fellowship (NTA Ref. No.: 211610083890).
\bibliographystyle{elsarticle-num}
\bibliography{reference.bib}
\end{document}